%% file: Nanopores-Protocells-arXiv.tex
\documentclass[preprint,12pt]{elsarticle}
\usepackage{amssymb}
\usepackage{amsmath}
\usepackage{graphicx}
\usepackage{epstopdf}
\usepackage[version=3]{mhchem}
\usepackage[usenames,dvipsnames]{xcolor}
\usepackage{array}
\usepackage{tikz}
\usetikzlibrary{arrows.meta,decorations.pathreplacing}
\usepackage[colorlinks=true,allcolors=blue]{hyperref}
\biboptions{sort&compress}
\journal{Journal of the Mechanics and Physics of Solids}

\newenvironment{widetext}{}{}
\newenvironment{ruledtabular}{}{}
\let\KERNi\i \let\KERNc\c \let\KERNd\d \let\KERNo\o \let\KERNb\b \let\KERNa\a \let\KERNk\k
\makeatletter
\def\bean{\begin{equation*}\begin{aligned}}
\def\eean{\end{aligned}\end{equation*}}
\def\bea{\begin{equation}\begin{aligned}}
\def\eea{\end{aligned}\end{equation}}
\def\ba{\begin{align*}}
\def\ea{\end{align*}}
\def\bc{\begin{center}}
\def\ec{\end{center}}
\def\bfi{\begin{figure}}
\def\efi{\end{figure}}
\def\vs{\vspace{5mm}}

\def\xra{\xrightarrow}

\def\cst{\ensuremath{\text{cst.}}}
\def\p{\ensuremath{\partial}}
\def\s{\ensuremath{\sigma}}
\def\e{\ensuremath{\varepsilon}}

\def\g{\ensuremath{\gamma}}

\def\H{\ensuremath{\mathcal{H}}}

\def\a{\ensuremath{\alpha}}
\def\b{\ensuremath{\beta}}
\def\c{\ensuremath{\mathrm{c}}}
\def\d{\ensuremath{\mathrm{d}}}

\def\i{\ensuremath{\mathbf{i}\,}}
\def\k{\ensuremath{\kappa}}
\def\o{\ensuremath{\omega}}
\def\rt{\ensuremath{\tilde{\rho}}}
\def\mt{\ensuremath{\tilde{\mu}}}
\def\dem{\ensuremath{{\delta_-}}}
\def\dep{\ensuremath{{\delta_+}}}
\makeatother

\begin{document}

\def\a{\ensuremath{\alpha}}
\def\s{\ensuremath{\sigma}}
\def\rt{\tilde{\rho}}
\def\mt{\tilde{\mu}}
\def\dem{{\delta_-}}
\def\dep{{\delta_+}}

\def\bean{\begin{equation*}\begin{aligned}}
\def\eean{\end{aligned}\end{equation*}}

\def\bea{\begin{equation}\begin{aligned}}
\def\eea{\end{aligned}\end{equation}}

\def\ba{\begin{align*}}
\def\ea{\end{align*}}

\def\bc{\begin{center}}
\def\ec{\end{center}}

\def\bfi{\begin{figure}}
\def\efi{\end{figure}}

\def\bp{\begin{pspicture}}
\def\ep{\end{pspicture}}

\def\vs{\vspace{5mm}}

\begin{frontmatter}
\title{The Conveyor Belt Effect: Lipid Transfer between the Leaflets of Protocells through the Nucleation of Nanopores}
\author[titech]{Sahraoui Chaieb\corref{cor1}\fnref{fn1}}
\ead{sahraoui.chaieb@gmail.com}
\author[csi]{Romain Attal}
\cortext[cor1]{Corresponding author}
\fntext[fn1]{Present address: Laboratory for Complex Systems, Takano 20-3, Kamakura, 247-0054, Kanagawa, Japan}
\address[titech]{Laboratory for Materials and Structures, Institute of Innovative Research, Tokyo Institute of Technology, 4259 Nagatsuta-cho, Midori-ku, Yokohama 226-8501, Japan}
\address[csi]{Cit\'{e} des Sciences et de l'Industrie, 30, Avenue Corentin-Cariou, 75019 Paris, France}

\begin{abstract}
We use a simple model to show how nanopores form in a lipid bilayer
and why they last. The rim of each pore is lined by a single monolayer.
Its bending acts like a line tension that closes large pores, but it opens small
ones, and the repulsion between the head-group dipoles adds a small contribution.
The resulting metastable pore has a diameter of about half the bilayer thickness.
Measured in units of the monolayer thickness, the pore radius depends only on the
product of this thickness and the spontaneous curvature of the lipids, an
instance of complete similarity.
When the two leaflets of a protocell are out of balance, for instance when
the inside is warmer or when new lipids are made inside, the pore acts like the
end of a conveyor belt, moving lipids from one leaflet to the other much
faster than across a membrane without pores. Pores matter for phospholipids, whose direct flip-flop is slow, but not
for single-chain amphiphiles, which flip within milliseconds. The temperature difference
that can be sustained across a membrane is, however, far too small to reshape a
protocell, whereas lipids made inside can drive the conveyor belt. This supports
the idea that simple physical processes could have helped early cells grow
and divide, which might have been important for the origin of life.
\end{abstract}

\begin{keyword}
bending elasticity \sep electrostatics \sep lipid membrane \sep nanopore \sep flip-flop \sep protocell  \sep origin of life
\end{keyword}
\end{frontmatter}

\section{Introduction}
If cellularity is at the basis of life \cite{morowitz_beginnings_1992},
one of the puzzles of the origin of life is to find a plausible sequence of
processes that drives abiotic matter to form autonomous, self-reproducing
protocells \cite{rasmussen_protocells_2009,smith_origin_2016}. Protocells are
simple prebiotic compartments, thought to resemble the primitive cellular
systems that existed before true cells emerged. They look like vesicles and
serve as models for abiogenesis, the process by which life may have arisen from
non-living matter.

Protocells lacked the elaborate structures of modern cells, such as
cytoskeletal proteins and division machinery like FtsZ
\cite{mercier_excess_2013}. Our hypothesis is that their division relied on
simpler physical mechanisms: growth and osmotic stress
\cite{essig_pump-leak_1968}, membrane instability and budding
\cite{miele_shape_2022,beltran-heredia_modeling_2017}, environmental
perturbations \cite{rubio-sanchez_thermally_2021}, autocatalytic feedback loops
\cite{nunes_palmeira_limits_2022}, or shear forces in prebiotic turbulent flows
\cite{roy_effect_2022}. Some of these scenarios are too rare to have sustained
life as we know it, and others rely on machinery that protocells lacked.

In \cite{attal_thermally_2021}, we proposed that a difference in temperature
between the inside and the outside of a protocell
could have triggered
its fission into two daughter protocells.
The hotter molecules of the inner leaflet move to the
outer leaflet, where they equilibrate with the colder environment.
The area of the outer leaflet therefore grows faster than that of the inner
leaflet, and the total mean curvature of the median surface increases until the
mother protocell splits into two. The activation energy of this translocation
(flip-flop) is, however, high, about $200$~kJ/mol according to
\cite{liu_12-diacyl-phosphatidylcholine_2005}, and in phosphatidylcholine vesicles its half-time ranges
from hours to days \cite{kornberg_inside-outside_1971,marquardt_1h_2017}.
Flip-flop is slow. A noticeable transfer of lipids between the leaflets
takes hours, or minutes at best, depending on how far the lipids are from their
melting transition \cite{john_transbilayer_2002}. It can be accelerated by
water-soluble peptides \cite{matsuzaki_antimicrobial_1996}.
Pore-forming peptides such as melittin also speed up flip-flop, down to
half-times of seconds \cite{fattal_pore-forming_1994}.
Membrane tension also raises the flip-flop rate without rupturing the
membrane \cite{hasan_effect_2018,levadny_rate_2013}, but the rate remains low.
One may ask whether a simpler process, with a lower energy cost, could lead to
the division of a protocell.

In this work, we propose that long-lived toroidal pores connecting the two
leaflets could act as mechanical catalysts for the passage of lipids from one
leaflet to the other. Like a conveyor belt driven by a difference between
the two leaflets of the vesicle (protocell), such as a temperature
difference \cite{attal_thermally_2021} or an asymmetric supply of
lipids, they would open the way to a division induced by an area mismatch
between the two leaflets.

The idea that transient pores mediate flip-flop is not new. Molecular dynamics
simulations show lipids crossing the bilayer along the walls of transient water
pores \cite{gurtovenko_molecular_2007}, and free-energy calculations give
pore-mediated flip-flop rates close to measured ones
\cite{tieleman_lipids_2006,sapay_thermodynamics_2009}. In supported bilayers,
flip-flop is several orders of magnitude faster than in vesicles, and this has
been attributed to pores at whose edges lipids cross quickly
\cite{marquardt_1h_2017}. Giant vesicles made of a mixture of cone- and
cylinder-shaped lipids open stable pores. The cone-shaped lipids cap the edges of
these pores, and the shapes of the pores reveal an asymmetric distribution of
lipids between the leaflets \cite{sakuma_pore_2010}. Temperature cycles drive
such binary vesicles through repeated divisions
\cite{jimbo_role_2016,sakuma_vesicles_2015}. Here we compute the size and the
energy of the pore with an elastic model, estimate how many pores there are and
how fast they transfer lipids, and ask which kind of difference between the
leaflets can drive enough transfer to reshape a protocell. The geometric
instability that then divides the protocell was modeled in
\cite{attal_thermally_2021}.

\begin{figure}[h]
\centering
\resizebox{\linewidth}{!}{\input{fig_pores.tex}}
\caption{Meridian sections of the three pore topologies. Polar heads are drawn
in blue and hydrocarbon tails in orange. (a) Hydrophilic toroidal pore of radius
$\rho$ in a bilayer of thickness $2h$, the structure studied here. The two
leaflets join into one monolayer that lines the rim, and lipids can diffuse
along it from the inner to the outer leaflet (arrow). (b) Hydrophobic pore,
whose wall exposes the tails to water. (c) Fenestration of a Golgi cisterna,
whose wall is a bilayer joining the two membranes that enclose the lumen.}
\label{fig:pores}
\end{figure}
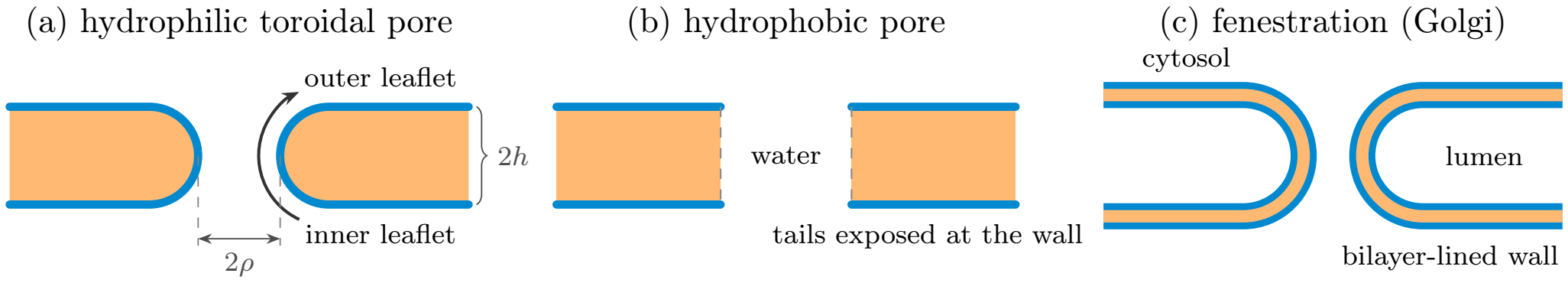

Nanopores also exist in eukaryotic cell membranes. Besides the nuclear
pores, which are made of transmembrane proteins, the cisternae of the
trans-Golgi, which transports lipids and proteins between the endoplasmic
reticulum and the plasma membrane, are fenestrated membrane sheets
punctured with bare pores $30$--$60$~nm in diameter
\citep{flickinger_fenestrated_1969}. These fenestrations result from the
fusion of interconnected tubules \citep{klumperman_architecture_2011}, and
their edges are bilayers (Fig.~\ref{fig:pores}c), unlike the
single-monolayer rim of the pores proposed here (Fig.~\ref{fig:pores}a). These fenestrations show that lipid membranes can sustain bare pores, but they do not directly support the mechanism proposed here.

Throughout this article, ``pore'' and ``nanopore'' mean the same thing:
a hydrophilic toroidal pore whose rim is lined by a single monolayer
(Fig.~\ref{fig:pores}a). This is not the same as a hydrophobic pore, whose wall
is made of hydrocarbon tails \cite{akimov_pore_2017} (Fig.~\ref{fig:pores}b),
or a Golgi fenestration, whose wall is a bilayer (Fig.~\ref{fig:pores}c). Only
in the toroidal pore can a lipid move from one leaflet to the other by lateral
diffusion along the rim.

Our article is organized as follows.
In Section~\ref{sec:formation}, we describe the energies involved in pore
formation. When a bilayer thins locally, the repulsion between polar heads
grows while the attraction between the tails weakens, and a pore connecting the
two leaflets can open. In Section~\ref{sec:stability}, we show that a toroidal
pore is metastable: the bending of the rim closes large pores and opens small
ones, and the head-group dipoles add a small repulsion.
In Section~\ref{sec:translocation}, we compute the molecular flux along the edge of a single pore
induced by the temperature difference between the inside and the outside.
The energy barrier of this process depends on the area per molecule in
the membrane.
The profile of the pore tends to minimize the overcrowding around
the equator (throat) of the pore and further lowers this barrier.
In Section~\ref{sec:discussion}, we discuss the source of the driving
force and the scope of the model.

\section{Pore Formation}\label{sec:formation}

The formation of a pore in a bilayer is based on the existence of two
stable, topologically distinct states: either the hydrophilic heads
of the membrane molecules form two disconnected surfaces separated by
the hydrophobic layer, or the two hydrophilic surfaces are connected
by a toroidal surface of negative Gaussian curvature.
The transition from one state to the other cannot be smooth,
so we model the shapes of the two kinds of surfaces
by different families of functions. The energy landscape separating these
two topologies results from four contributions:
(1) the tilt energy, $\mathcal{E}_t$, which depends on
the shear deformations of the bilayer and comes from the contact of
hydrophilic heads with hydrophobic tails
\cite{kopelevich_correlation_2015};
(2) the bending energy, $\mathcal{E}_b$, which depends on the angle between
adjacent molecules and is expressed by the Helfrich curvature energy
\cite{helfrich_elastic_1973}, which Steigmann formulated within the
continuum mechanics of fluid films \cite{steigmann_fluid_1999};
(3) the attractive hydrophobic interaction between the hydrophobic
tails; (4) the electrostatic energy, $\mathcal{E}_e$, between the polar heads.
The local thinning need not be imposed from outside. Thermal fluctuations
produce it, and they become more likely as the membrane tension increases and as
the lipids approach their melting transition
\cite{akimov_pore_2017,antonov_appearance_1980,gallaher_ion-channel-like_2010}.

\subsection{Area Energy}
\begin{figure}
\centering
\includegraphics[width=80mm]{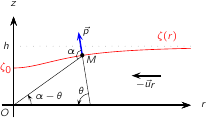}
\caption{Profile of the membrane before pore formation.
$\theta$ is the tilt angle with respect to the median
plane of the membrane.}
\label{fig:zeta}
\end{figure}

The formation of a pore results from a local reduction of the thickness.
For simplicity, we assume that this deformation is axisymmetric about an
axis normal to the median plane, and that the two layers are mirror images of
each other with respect to this plane. Let $\zeta(r)$ be a positive function of $r\geq 0$ such that
$\zeta(r)$ increases from $\zeta(0)=\zeta_0$ to $\zeta(+\infty)=h$
where $h$ is the thickness of the unperturbed monolayer
(Fig.~\ref{fig:zeta}).
This function represents the half-thickness of the hydrophobic
layer as a function of the distance to the origin in the median plane,
of equation $z=0$. The angle around this axis is denoted $\varphi$.
If this hydrophobic layer is incompressible, each molecule occupies a
fixed volume $v=ah$, where $a$ is the reference (planar) area per
molecule. On a planar bilayer this gives $a(r)\,\zeta(r)=ah$, i.e. the
naive rule $a(r)=ha/\zeta(r)$. On a \emph{curved} monolayer this rule is
incomplete: volume conservation couples the area per molecule to the
director $\vec n$ through its splay. To leading order in the curvature,
the complete incompressibility condition reads \cite{hamm_kozlov_2000}
\begin{equation}
\zeta(r) = h - \frac{h^2}{2}\,\nabla\!\cdot\vec n - h\,\frac{a(r)-a}{a},
\qquad
a(r) = a\left[\,1 + \frac{h-\zeta(r)}{h} - \frac{h}{2}\,\nabla\!\cdot\vec n\,\right],
\label{eq:incomp}
\end{equation}
where $\nabla\!\cdot\vec n = \nabla\!\cdot\vec t - 2H$ ($\vec t$ the tilt
vector, $\nabla\!\cdot\vec N=-2H$): the splay term is the curvature
correction to $a(r)=ha/\zeta(r)$. Equation~\eqref{eq:incomp} is the
weak-curvature ($h\kappa\ll1$) form, appropriate for the shallow dimple
of this section. At the pore rim, however, the tube radius equals the
lipid length, $h\kappa_{\text{tube}}=1$, and the linearization is no
longer adequate; there we impose the \emph{same} volume conservation
exactly, through Guldin's theorem (Appendix), which yields the
area per molecule
\begin{equation}
a_{\rm rim}(\theta) = a\,\frac{\sigma-\cos\theta}{\sigma-\tfrac23\cos\theta},
\qquad \sigma=1+\rho/h ,
\label{eq:alpharim}
\end{equation}
the exact rim form of Eq.~\eqref{eq:incomp}. It is $a_{\rm rim}(\theta)$, not
the constant $a$, that sets the head-group surface density entering the
electrostatic sum of Sec.~\ref{sec:stability}.
The area variations cost an elastic energy that increases as the membrane
thins:
\begin{eqnarray}
\mathcal{E}_a &= \gamma \int_0^{+\infty} dr\, 2\pi r
\big( \sqrt{1+\zeta'(r)^2} - 1 \big) \\
& \simeq \frac{\gamma}{2} \int_0^{+\infty} dr\, 2\pi r
\zeta'(r)^2 \quad \text{if} \ \zeta'(r)^2 \ll 1 .
\end{eqnarray}
where $\gamma$ is the surface tension coefficient for a single layer.
From now on we assume that the area of the membrane is fixed
so that $\mathcal{E}_a$ is constant.
The area energy therefore drops out of the energy balance of the pore. We
keep it only because the thinning it describes motivates the
incompressibility condition~\eqref{eq:incomp}.

\subsection{Bending Energy}\label{sec:bending}
We retain the lipid spontaneous curvature $K_0$: on the nearly flat
dimple it merely renormalizes the membrane tension
\cite{chaieb_spontaneous_1998}, but on the curved pore rim it shifts the
equilibrium (Sec.~\ref{sec:stability}). Following \cite{berger_differential_1988_fr},
the mean curvature, $H$, of the surface of revolution generated
by the meridian curve $\zeta(r)$ is
\begin{eqnarray}
H &:= \frac{1}{2R_1} + \frac{1}{2R_2} \\
R_1 &= \frac{r \sqrt{1+\zeta'(r)^2}}{\zeta'(r)} \\
R_2 &= \frac{\big( 1+\zeta'(r)^2 \big)^{3/2}}{\zeta''(r)}
\end{eqnarray}
and, following Helfrich with the spontaneous curvature included
\cite{hamm_kozlov_2000,kollmitzer2013monolayer}, the bending energy density is
$\tfrac{\kappa_b}{2}(2H-K_0)^2$, with $2H=C_1+C_2$ the total curvature,
$\kappa_b$ the bending modulus of a single layer, half the bilayer modulus measured in \cite{rawicz_effect_2000}, and $K_0$ the spontaneous
curvature:
\begin{equation}
\mathcal{E}_b = \frac{\kappa_b}{2}\iint d S\,(2H-K_0)^2 .
\end{equation}
The spontaneous curvature depends on the lipids that form the monolayer.
For a single layer of bilayer-forming phosphatidylcholines it is small,
$K_0\simeq-0.09$~nm$^{-1}$ for DOPC and
$-0.02$~nm$^{-1}$ for POPC\footnote{We use the usual abbreviations. PC and PE
stand for phosphatidylcholine and phosphatidylethanolamine. DO, DP and DS for
two oleoyl, two palmitoyl or two stearoyl chains; and PO and SO for one
palmitoyl or one stearoyl chain combined with an oleoyl chain.}, whereas
phosphatidylethanolamines and cholesterol, which form inverted phases on their
own, have values of $-0.3$ to $-0.5$~nm$^{-1}$ \cite{kollmitzer2013monolayer}. We take as reference a fluid
phosphatidylcholine bilayer, for which all the parameters of
Table~\ref{tab:table3} have been measured, with $-0.1\leq K_0\leq0$~nm$^{-1}$. The
effect of $K_0$ on the equilibrium pore is evaluated in Sec.~\ref{sec:stability}
and \ref{app:forces}. Prebiotic membranes were more likely made of
single-chain amphiphiles such as fatty acids
\cite{deamer_role_2017,hanczyc_experimental_2003}. We return to them in
Sec.~\ref{sec:supply}.

The Helfrich energy also contains the Gaussian term $\bar\kappa\iint K\,dS$,
where $K=1/(R_1R_2)$ is the Gaussian curvature and $\bar\kappa$ the saddle-splay
modulus of a single layer. By the Gauss--Bonnet theorem, its integral depends
only on the topology of the surface and on its boundary. It does not depend on
the radius of the pore and so exerts no force on the edge, which is why it is
absent from the force balance of Sec.~\ref{sec:stability}. It does, however,
contribute to the energy needed to form the pore. On the toroidal rim of
Sec.~\ref{sec:stability}, $K=-\cos\theta/[h(\rho+h(1-\cos\theta))]$ and
$\iint K\,dS=-4\pi$, so joining two separate layers into a single layer that
lines the pore costs $\Delta\mathcal{E}_G=-4\pi\bar\kappa>0$,
since $\bar\kappa<0$ for lipid monolayers \cite{hu_determining_2012,hu_gaussian_2013,zelisko_determining_2017}.
With $\bar\kappa\simeq-(0.8$--$1.0)\,\kappa_b$ \cite{hu_gaussian_2013} this
amounts to $50$--$180\,k_BT$, more than the energy of formation inferred from
flip-flop rates in Sec.~\ref{sec:stability}. The curvature energy is, however,
pushed to the limit of its validity on a rim whose radius of curvature equals
the length of a lipid, where higher-order terms in the curvatures would
contribute \cite{kulkarni_fluctuations_2023}. For this reason we calibrate
the energy of formation of the pore against experiments rather than compute
it.

\subsection{Tilt and Electrostatic Energy}
The repulsion between the polar heads, modeled below as dipoles,
increases slightly when the bilayer is squeezed. The heads are spread apart by
the pressure on the membrane near the origin, and they also tilt because part of
their hydrophobic tails becomes horizontal. Let $\theta(r)$ be the angle from the dipole,
$\vec p$, of this head to the unit radial vector, $-\vec{u}_r$ (Fig.~\ref{fig:zeta}).
We parametrize the dipole orientation by
\begin{equation}
\tan\theta(r) = \frac{\zeta(r)}{h - \zeta(r)},
\label{eq:theta}
\end{equation}
motivated by the kinked shape of membrane molecules
\cite{seelig_deuterium_1977}.  In the
unperturbed layer, $\zeta=h$ and $\theta=\pi/2$, so the dipole is normal to the
median plane. Where the layer is fully thinned, $\zeta\to0$ and $\theta\to0$, and
the dipole lies in the median plane, pointing toward the axis. We stress that $\theta(r)$ is \emph{not} the elastic tilt. It is a
purely geometric angle that fixes the direction of the head dipole in the
electrostatics below.
Tilt and thickness
change are independent deformations \cite{hamm_kozlov_2000}. A monolayer
can be sheared without changing its thickness, and can be thinned without
tilting. The elastic tilt is the Hamm--Kozlov vector
$\vec t=\vec n/(\vec n\cdot\vec N)-\vec N\simeq\vec n-\vec N$, with
$\vec n$ the director and $\vec N$ the normal to the neutral surface
\cite{leikin1996measured}; in equilibrium $\vec t=0$, and the tilt energy is
quadratic in the small parameter $t=|\vec t|$,
\begin{equation}
\mathcal{E}_t = \frac{\kappa_t}{2}\iint d S\;t^2 ,
\end{equation}
with $\kappa_t$ of order the hydrocarbon--water interfacial tension.
This is the elastic energy of a deviation of the director from the normal
to the dividing surface, that is, of a shear of the hydrocarbon chains at fixed
thickness. Interactions between neighboring polar heads contribute to it. On
the hydrophilic toroidal rim the director stays normal to the tube, so
$\vec t=0$ and the tilt does not enter the equilibrium pore radius; it is
relevant only to the formation pathway.
\begin{figure}[tbhp]
\centering
\includegraphics[width=0.9\linewidth]{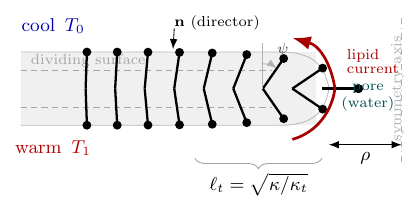}
\caption{Geometry of the hydrophilic toroidal rim. The director $\vec{n}$
tilts by an angle $\psi$ away from the membrane normal near the pore (radius
$\rho$), and relaxes back to the normal over the characteristic tilt decay
length $\ell_t=\sqrt{\kappa_b/\kappa_t}$, set by the ratio of the bending
modulus $\kappa_b$ to the tilt modulus $\kappa_t$. With the Table~\ref{tab:table3}
values this is $\ell_t\sim0.4$--$1.4$~nm, comparable to the pore radius itself.
A difference between the leaflets, for instance a temperature gap $T_1>T_0$ (warm inside, cool outside), drives the lipid current along the rim.}
\label{fig:tiltedge}
\end{figure}

The tilt relaxation length $\ell_t=\sqrt{\kappa_b/\kappa_t}$
(Fig.~\ref{fig:tiltedge}) is comparable to the pore radius (see below), so tilt distortions are confined to within $\sim\ell_t$
of the rim. As the membrane thins near the origin, the dipoles tilt
toward the $z$-axis and repel one another strongly. The angle $\theta(r)$ becomes discontinuous at $r=0$
and we must take into account the strong repulsion between the dipoles
at the origin. This force is responsible for the rupture of the
membrane and the formation of a pore.
To model this singularity, we represent each portion
of angle $d\varphi$ of the membrane by a single effective dipole which
creates at the origin the same electric field as a meridian
(vertically cut) portion of angle $d\varphi$ of the membrane
(Figs.~\ref{fig:pore2} and \ref{fig:pore3}).
If $\vec{p}$ denotes the dipolar moment of each molecule, occupying
the area $a(r)$, this portion of angle $d\varphi$ creates at the origin
the electric potential
\begin{eqnarray}
d V_0 &=
\frac{2p}{4\pi\epsilon} \int_0^{+\infty} d r \, r\,d\phi\,
\frac{\sqrt{1+{\zeta'(r)}^2}}{r^2 + \zeta(r)^2} \,
\frac{\cos\alpha(r)}{a(r)}
\end{eqnarray}
where $\epsilon$ is the dielectric permittivity of the hydrophobic
medium and $\alpha(r)$ is the angle from $\vec{p}$, the dipole at
$M$, to $\overrightarrow{MO}$, as indicated in Fig.~\ref{fig:zeta}.
Using the trigonometric relations
\begin{equation}
\tan(\alpha-\theta) = \frac{\zeta(r)}{r} \quad \text{and}
\quad \tan\theta = \frac{\zeta(r)}{h-\zeta(r)} \end{equation}

\begin{equation}
\cos\alpha(r) =
\frac{\pm(\zeta(r)^2-(h-\zeta(r))r)}{\sqrt{\zeta(r)^2(h-\zeta(r)-r)^2+(\zeta(r)^2-(h-\zeta(r))r)^2}} ,
\end{equation}
we obtain the effective dipole density, $d\mu_\rho$, on a circle
of arbitrary radius, $\rho$, centered at the origin and contained
in the median plane of the membrane:
\begin{equation}
d\mu_{\rho} = d\phi\, \frac{p\rho^2}{ha}
\int_0^{+\infty} d r\,
\frac{2r\sqrt{1+{\zeta'(r)}^2}}{r^2 + \zeta(r)^2}
\zeta(r) \cos\alpha(r)
\end{equation}
\begin{equation}
d V_0 = \frac{d\mu_{\rho}}{4\pi\varepsilon {\rho}^2}
\end{equation}
As the membrane becomes thinner, $\zeta(r) \to 0$ for
some small, fixed value of $r$, hence the attractive force per unit angle,
$-\tilde{\gamma} r \zeta(r)/h$, also goes to zero, whereas the repulsive force
between the effective dipoles, $d\mu_\rho$, increases to some
positive limit value. Since $a(r)$ increases near the origin, water
molecules are more likely to enter the hydrophobic layer, which raises its
permittivity. Polar heads surrounded by enough water can then plunge into this
layer more easily.

\section{\bf Pore Stability}\label{sec:stability}

\begin{figure}[tbhp]
\centering
\includegraphics[width=80mm]{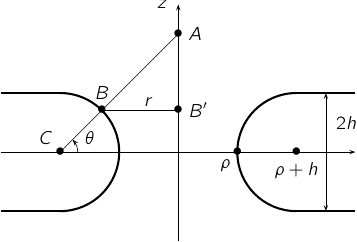}
\caption{Meridian section of a toroidal pore of radius $\rho$,
in a bilayer of thickness $2h$.}
\label{fig:pore1}
\end{figure}

Here we assume that a toroidal pore has already formed
(Fig.~\ref{fig:pore1}) and study its stability.
Following \cite{berger_differential_1988_fr}, the principal
radii of curvature at $B$ are:
\begin{eqnarray}
&R_1 &= -BA = -\frac{BB'}{\cos\theta} =
-\frac{\rho+h(1-\cos\theta)}{\cos\theta} <0 \\
&R_2 &= BC = h >0 \\
\end{eqnarray}
with $-{\pi}/{2} \leq \theta \leq {\pi}/{2}$.
The distance to the axis of symmetry is
\begin{equation}
  r = \rho+h(1-\cos\theta) = BB'
\end{equation}

The mean curvature at $B$ is:
\begin{eqnarray} \nonumber
   H := \frac{1}{2 R_1} + \frac{1}{2 R_2}
&=& \frac{\rho+h(1-2\cos\theta)}{2h \big( \rho+h(1-\cos\theta) \big)}
\quad \text{if } r < \rho+h \\
&=& 0 \quad \text{if } r > \rho+h
\end{eqnarray}

Note that $H$ is discontinuous at $\theta = \pm\pi/2$ ($r=\rho+h$),
but this expression gives us an upper bound for the elastic energy of the pore. If we used a minimal surface
$(H=0)$ like a catenoid, of equation $r = \rho \cosh(z/\rho)$,
we could not connect it smoothly to the horizontal layers
and the singularity would be stronger.
The area measure at $B$ is $d S = h\,d\theta\,r\,d\phi$
and the bending energy of this pore, for $K_0=0$ (the spontaneous curvature is added in \ref{app:forces}), is
\cite{boal_mechanics_2012}:
\begin{eqnarray}\nonumber
\mathcal{E}_b & :=& \frac{\kappa_b}{2} \iint (2H)^2 \, d S
= 4\pi\kappa_b h \int_{-\pi/2}^{\pi/2} d\theta \, r H^2 \\ \nonumber
{} &=& \frac{\pi\kappa_b}{h} \int_{-\pi/2}^{\pi/2} d\theta \,
\frac{(r-h\cos\theta)^2}{r} \\
&=& \frac{\pi\kappa_b}{h} \int_{-\pi/2}^{\pi/2} d\theta
\left( r-2h\cos\theta + \frac{h^2\cos^2\theta}{r} \right) \nonumber
\end{eqnarray}

where $\kappa_b$ is the bending modulus of a single layer.
By differentiating under the integral, we obtain the radial
force density due to this bending energy:
\begin{equation}\nonumber
    f_b = -\frac{\partial\mathcal{E}_b}{\partial\rho}
= -\frac{\pi^2\kappa_b}{h} + \pi\kappa_b h \int_{-\pi/2}^{\pi/2}
\left(
\frac{\cos\theta}{\rho+h(1-\cos\theta)}
\right)^2 \,d\theta
\end{equation}

The asymptotics of $f_b$, when $\rho\to +\infty$, is:
\begin{equation}
   f_b
= -\frac{\pi^2\kappa_b}{h} + \mathcal{O}(\rho^{-2}) < 0
\label{fb1}
\end{equation}

\begin{figure}[tbhp]
\centering
\includegraphics[width=.8\linewidth]{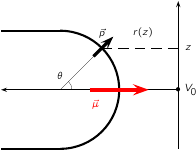}
\caption{The effective dipole, $\vec\mu$,
creates at the origin the same potential, $V_0$, as the molecular
dipoles, $\vec{p}$, of a portion of angle $d\varphi$.}
\label{fig:pore3}
\end{figure}

Since $f_b < 0$ when $\rho \gg h$, large pores shrink under this line tension. However, for small pores $(\rho \ll h)$ we have:
\begin{equation*}
   f_b
= \frac{\pi^2\kappa_b\, h^{1/2}}{\sqrt{2}\,\rho^{3/2}} + \mathcal{O}(\rho^{-1/2}) > 0
\qquad (\rho \to 0^+)
\end{equation*}
Therefore, \emph{the bending energy prevents small pores from collapsing.}
Moreover, for small radius, the opposite electric dipoles repel one another
(Fig.~\ref{fig:pore3}).
\begin{figure}[tbhp]
\centering
\includegraphics[width=.8\linewidth]{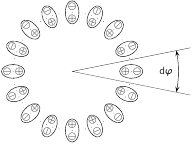}
\caption{Equatorial section of a small toroidal pore:
the repulsive interaction of polar heads prevents the pore from collapsing.}
\label{fig:pore2}
\end{figure}
To estimate the repulsive electric force $f_e$, we first compute the
electrostatic potential, $V_0$, created by these dipoles
at the center of the pore:
\begin{eqnarray*}
   z &=& h\sin\theta \\
r &=& \rho+h(1-\cos\theta) \\
d S &=& r d\phi \, h d\theta \\
V_0 &=& \frac{1}{4\pi\epsilon} \,
\int_{-\pi/2}^{\pi/2} h d\theta
\int_0^{2\pi} r\,d\phi \,
\frac pa \frac{\cos\theta}{r^2+z^2}
\end{eqnarray*}

Each sector of angle $d\phi$ carries an effective dipole:

\begin{equation*}
  d\mu = \frac{p\rho^2}{a} \,d\varphi\,
\int_{-\pi/2}^{\pi/2} hd\theta\,
\frac{\big(\rho + h(1-\cos\theta)\big) \cos\theta}
{\big(\rho + h(1-\cos\theta)\big)^2+h^2\sin^2\theta}
\end{equation*}

To estimate the electrostatic energy of the hydrophilic layer,
we replace the membrane by $N = \lfloor {2\pi\rho}/{\sqrt a} \rfloor$
regularly spaced dipoles $\vec{\mu}$, each pointing toward the origin, on
a circle of radius $\rho$, where $a$ is the area per lipid.
Each dipole $\vec{\mu}$ occupies an arc of length $\simeq \sqrt a$
and angle $d\phi = 2\pi/N \simeq \sqrt a /\rho$ on a circle of radius
$\rho$ (Fig.~\ref{fig:pore2}). Let $\tilde{\rho} = \rho/h$ and $\sigma = 1+\tilde{\rho}$.
The intensity of this dipole is obtained as a function of $\sigma$ in \ref{app:forces}.
Because the area per lipid is not uniform along the rim but follows the
incompressibility (crowding) profile
$a_{\rm rim}(\theta)=a\,(\sigma-\cos\theta)/(\sigma-\tfrac23\cos\theta)$ of
\ref{app:crowding}, the dipole surface density is $p/a_{\rm rim}(\theta)$, and the
effective dipole carries the kernel $(\sigma-\tfrac23\cos\theta)$:
\begin{eqnarray*}
  d \mu &:=& \frac{ph}{\sqrt a}\,\tilde\mu(\sigma),\qquad
\tilde\mu(\sigma) = \int_{-\pi/2}^{\pi/2}
\frac{(\sigma-\tfrac23\cos\theta)\cos\theta}%
{\sigma^2-2\sigma\cos\theta+1}\,d\theta \\
&=& \mu_1(\sigma) + \tfrac13 J(\sigma),
\end{eqnarray*}
where $\mu_1(\sigma)=\frac1\sigma+\frac{\pi}{2\sigma^2}
+\frac{\sigma^2+1}{\sigma^2}\arctan\frac1\sigma$ and $J(\sigma)$ are
evaluated in closed form in \ref{app:forces} (both vanish as $\sigma\to\infty$).

\begin{figure}[tbhp]
\centering
\includegraphics[width=.8\linewidth]{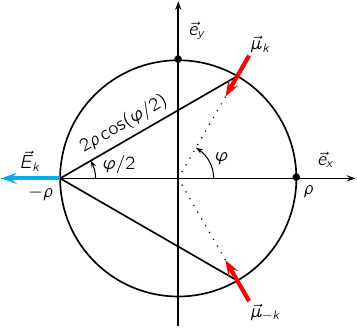}
\caption{Each pair $(\vec\mu_k,\vec\mu_{-k})$
of effective dipoles creates a radial electric field
at $(-\rho,0)$.}
\label{fig:pore4}
\end{figure}
Using the basis
\begin{eqnarray*}
   \vec{u} &=& -\cos\phi\, \vec{e}_x -\sin\phi\, \vec{e}_y \\
\vec{v} &=& \sin\phi\, \vec{e}_x -\cos\phi\, \vec{e}_y
\end{eqnarray*}

the electric field, $\vec{E}_k$, created at $(-\rho,0)$ by the $k$-th
dipole, $\vec\mu_k$, located at $(\rho\cos 2\phi,\rho\sin 2\phi)$ is
\begin{equation*}
\vec{E}_k =
\frac{\mu \big( (3\cos^2\phi -1) \,\vec{u}
- 3\cos\phi \sin\phi \,\vec{v} \big)}{4\pi\epsilon (2\rho\cos\phi)^3} .
\end{equation*}
The conjugate dipoles, $\vec{\mu}_k$ and $\vec\mu_{-k}$, create
at $(-\rho,0)$ the field
\begin{eqnarray*}
   \vec{E}_k + \vec{E}_{-k}
&=& \frac{2\mu \big( (3\cos^2\phi -1) \cos\phi
- 3\cos\phi \sin^2\phi \big)}{4\pi\epsilon (2\rho\cos\phi)^3}
\, \vec{e}_x \\
&=& \frac{\mu}{16\pi\epsilon\rho^3}
\left( 3-\frac{2}{\cos^2\phi} \right) \, \vec{e}_x
\end{eqnarray*}

Since $\vec\mu_k = \vec\mu_{-k}$ when $\phi=2k\pi/N=0$,
the field $\vec{E}_0$ is:
\begin{equation*}
   \vec{E}_0 = \frac{-\mu}{16\pi\epsilon\rho^3} \,\vec{e}_x
\end{equation*}

For simplicity, we assume that $N$ is even.
The electrostatic energy of the dipole
$\vec{\mu}_{N/2} = \mu\,\vec{e}_x$,
located at $(-\rho,0)$, is then:
\begin{eqnarray*}
    \mathcal{E}_e &=& -\sum_{k=0}^{\frac N2 -1} \vec\mu \cdot \vec{E}_k \\
&=& \frac{\mu^2}{16\pi\epsilon \rho^3}
\left( 1 - 3 \left( \frac N2 -1 \right)
+2 \sum_{k=1}^{\frac N2 -1} \frac{1}{\cos^2(k\pi/N)}
\right)
\end{eqnarray*}

If $N$ is sufficiently large, the trigonometric sum is
\begin{equation*}
  \sum_{k=1}^{\frac N2 -1} \frac{1}{\cos^2(k\pi/N)}
\simeq \frac{N^2}{6}
\end{equation*}

and the electrostatic energy becomes:
\begin{equation}
\mathcal{E}_e  \simeq \frac{\mu^2}{16\pi\epsilon \rho^3}
\left( \frac{N^2}{3} - \frac{3N}{2} +4\right)
\label{eq:Edip}
\end{equation}
Since $N = \lfloor {2\pi\rho}/{\sqrt a} \rfloor$,
we obtain the dipolar energy as a function of $\rho$:
\begin{equation*}
    \mathcal{E}_e = \frac{\mu^2}{16\pi\epsilon}
\left(
\frac{4\pi^2}{3a\rho}
- \frac{3\pi}{\sqrt a\rho^2} + \frac{4}{\rho^3}
\right) \simeq \frac{\pi\mu^2}{12\epsilon a\rho}
\end{equation*}

The last approximation assumes that the pore area is much larger than the
area per lipid, {\it i.e.} $\pi\rho^2 \gg a$.
The electric force exerted by the pore on each effective dipole
$\vec{\mu}$ is radial and repulsive and is of the form:
\begin{equation*}
   f_e = -\frac{\partial\mathcal{E}_e}{\partial\rho}
= \frac{\pi}{12\epsilon a}
\left(
\frac{\mu^2}{\rho^2}
- \frac{2\mu}{\rho}
\frac{\partial\mu}{\partial\rho}
\right)
\end{equation*}
The dipolar repulsion acts across an electrolyte, so it is screened over
the Debye length $\lambda_D$ (about $0.8$~nm at physiological ionic strength and $0.4$~nm in sea water). Screening multiplies each pair interaction in
$\mathcal{E}_e$ by $e^{-s/\lambda_D}$, where $s$ is the separation of the
two effective dipoles. Since the dipoles on the rim are spaced by
$\sqrt a$, the $m$-th neighbor sits at $s_m\simeq m\sqrt a$, and the
near-neighbor sum that builds $\mathcal{E}_e$ becomes
\begin{equation}
\mathcal{E}_e^{\,\text{scr}}
= \frac{\mu^2}{2\pi\epsilon\rho}\sum_{m\ge1}\frac{e^{-m\sqrt a/\lambda_D}}{m^2 a}
= G(\lambda_D)\,\mathcal{E}_e,
\qquad
G(\lambda_D)=\frac{6}{\pi^2}\,\mathrm{Li}_2\!\big(e^{-\sqrt a/\lambda_D}\big),
\label{eq:screen}
\end{equation}
with $\mathrm{Li}_2$ the dilogarithm. Note that
$G(\lambda_D)$ is independent of $\rho$. The dominant separations
$s_m\simeq m\sqrt a$ are fixed by the in-plane lipid spacing, not by the
pore radius, so screening rescales $f_e$ without changing its
$\rho$-dependence. The spacing $\sqrt a\simeq0.8$~nm is comparable to $\lambda_D$ at
physiological ionic strength, where $G\simeq0.25$, and larger than $\lambda_D$ in
sea water, where $G\simeq0.09$. Screening thus reduces the electrostatic energy
four- to tenfold. Yet for $K_0=0$ and $h=2$~nm the equilibrium radius only moves
from $\rho_{\text{eq}}\simeq1.26$~nm without screening to $1.22$~nm at
$\lambda_D=0.8$~nm and $1.20$~nm at $\lambda_D=0.4$~nm. The reason is that the
bending force $f_b$ dominates the balance, while the electrostatic force enters
with the small weight $\eta\simeq6\times10^{-3}$, the electro-elastic number 
 introduced below and in \ref{app:forces}. Bending
alone gives $\rho_{\text{eq}}\simeq1.20$~nm. The screened balance $G(\lambda_D)f_e+f_b=0$ therefore
still has a single stable root for all parameters in Table~\ref{tab:table3}.

\begin{figure}[tbhp!]
\centering
\includegraphics[width=.85\linewidth]{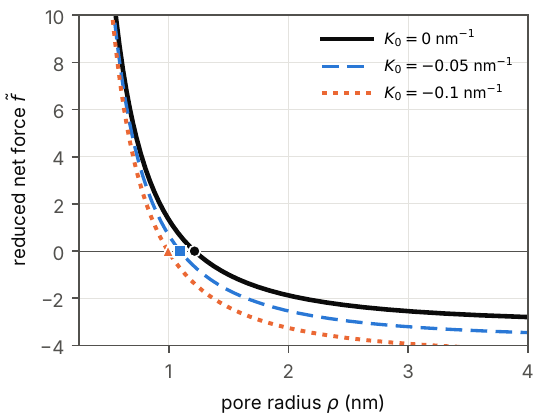}
\caption{Reduced net force
$\tilde f(\rho)=G(\lambda_D)\,\eta\,g_e+g_b+2\pi\hat K_0-\pi\hat K_0^2$
versus pore radius $\rho=(\sigma-1)h$, for several spontaneous curvatures
$K_0$ (with $\hat K_0\equiv K_0 h$). This $\tilde f$ is dimensionless: it
is $f_e+f_b$ in units of $\pi\kappa_b/h$. The force is positive (opening)
at small $\rho$ and negative (closing) at large $\rho$, so each zero
crossing (dots) is a local energy minimum, i.e.\ a metastable pore (the
intact bilayer remaining the global minimum). For $K_0=0$ (thick solid line),
$-0.05$ (dashed) and $-0.1$~nm$^{-1}$ (dotted), with $h=2$~nm and $\lambda_D=0.8$~nm,
 the equilibrium radii are $\rho_{\text{eq}}\simeq1.0$--$1.2$~nm ($2\rho_{\text{eq}}\simeq2.0$--$2.4$~nm).}
\label{fig:sigma}
\end{figure}

This repulsive force between the dipoles, together with the bending force 
at small radius, prevents the pores from collapsing.
At equilibrium, the two forces cancel each other and the pore reaches
a radius $\rho_{\text{eq}} = h\tilde{\rho}_{\text{eq}}$, which is a solution of
the equation $f_e+f_b = 0$. The computation of $f_e$ and $f_b$ is carried
out in \ref{app:forces}. Solving the screened balance $G(\lambda_D)f_e+f_b=0$ (standard-Helfrich
bending, spontaneous curvature $K_0$, Debye screening) with the
parameters of Table~\ref{tab:table3} gives a single stable root (figure
\ref{fig:sigma}). For $K_0=0$, $\sigma_{\text{eq}}\simeq1.61$
($\rho_{\text{eq}}\simeq1.22$~nm for $h=2$~nm). For the physical range
$K_0\simeq-0.1$ to $0$~nm$^{-1}$ and the values of $h$ of Table~\ref{tab:table3},
\begin{equation*}
\sigma_{\text{eq}} \simeq 1.47\text{--}1.63, \qquad
\rho_{\text{eq}} \simeq 0.9\text{--}1.6~\text{nm} .
\end{equation*}
The equilibrium pore is therefore a metastable opening $1.8$--$3.2$~nm across,
within the range of the metastable nanopores observed experimentally
\cite{melikov_2001,karatekin_cascades_2003}. Because $f_e$ is the force on a
single effective dipole, the electrostatic force on the whole rim is larger by a
factor of order $N/2\approx4$. Using this total force instead raises
$\sigma_{\text{eq}}$ by at most $0.08$, again because bending dominates the
balance.

A classical result of potential theory, Gauss's theorem on the solid
angle, shows that this simple description is good enough (\ref{app:potential}).
The head groups line the whole surface of the hydrocarbon core, including the
rim, and a closed dipole layer of this kind produces no field outside the layer.
The field of the rim dipoles is therefore cancelled by that of the flat
leaflets, and Debye screening plays no role. Across the layer the potential
simply jumps by $p/(a\epsilon)\simeq0.18$~V, comparable to measured membrane
dipole potentials. The electrostatic energy is stored inside the head-group
layer. There it depends on the local curvature and acts as a positive shift
$\Delta K_0\simeq0.02$~nm$^{-1}$ of the spontaneous curvature. For $K_0=0$ and
$h=2$~nm the equilibrium radius becomes $\rho_{\text{eq}}\simeq1.25$--$1.28$~nm,
compared with $1.22$~nm for the effective dipoles above and $1.20$~nm for bending
alone. The two treatments of the electrostatics thus give the same pore: bending
sets its radius, and electrostatics widens it by
$\Delta\rho\simeq(0.01$--$0.04)\,h$.

\begin{figure}[tbhp]
\centering
\includegraphics[width=\linewidth]{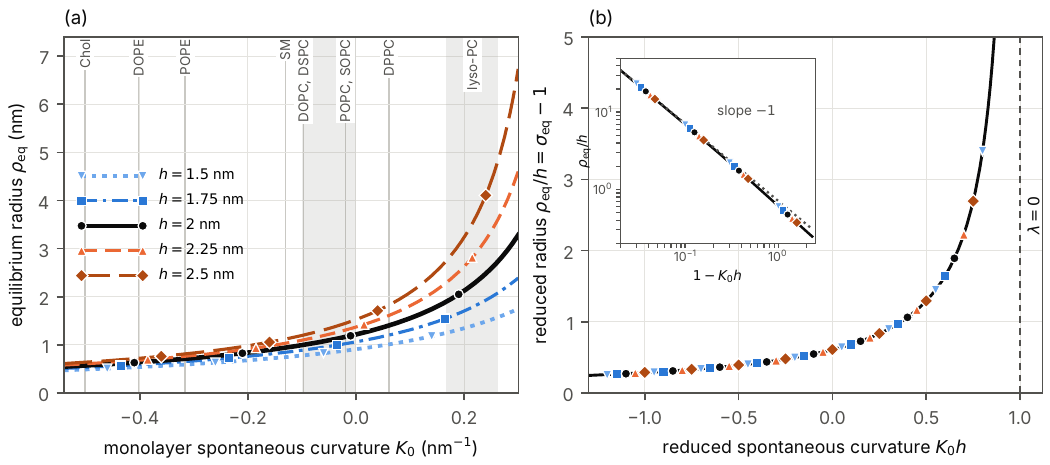}
\caption{Equilibrium radius of the pore, the zero of the reduced force of
Fig.~\ref{fig:sigma}, as a function of the monolayer spontaneous curvature,
with the parameters of Fig.~\ref{fig:sigma}. (a) $\rho_{\text{eq}}$ against $K_0$
for $h=1.5$ (dotted), $1.75$ (dash-dotted), $2$ (thick solid), $2.25$ (dashed) and
$2.5$~nm (long dashes). Thin vertical lines mark the spontaneous
curvatures measured at $37\,^{\circ}\mathrm{C}$ for cholesterol, DOPE, POPE, egg
sphingomyelin (SM), DOPC and DSPC, POPC and SOPC, and DPPC
\cite{kollmitzer2013monolayer}. The shaded band on the right is the range of the
lysophosphatidylcholines \cite{fuller_influence_2001}, and the one on the left
the range $-0.1\le K_0\le0$~nm$^{-1}$ used in the text. (b) Reduced radius
$\rho_{\text{eq}}/h=\sigma_{\text{eq}}-1$ against $K_0h$. The symbols, for the
values of $h$ in (a), collapse onto the single curve $\Phi_0(K_0h)$ (solid line), as
complete similarity predicts. The dashed vertical line marks the threshold
$K_0h=1$, where the line tension of Eq.~\eqref{eq:lambda} vanishes. The inset
shows the same results against $1-K_0h$ on logarithmic axes, where the asymptote
$\rho_{\text{eq}}/h\simeq1/[\sqrt2\,(1-K_0h)]$ is the dotted line of slope $-1$.}
\label{fig:rhoK0}
\end{figure}

Figure~\ref{fig:rhoK0} extends this result to the whole range of
spontaneous curvatures measured for membrane lipids, from cholesterol to the
lysophosphatidylcholines \cite{kollmitzer2013monolayer,fuller_influence_2001}.
The equilibrium radius increases monotonically with $K_0$. It is about $0.6$~nm
for cholesterol and the phosphatidylethanolamines, so small that the rim holds
only about five lipids, and $1.9$--$2.7$~nm for the lysophosphatidylcholines at
$h=2$~nm.

When the radius is measured in units of $h$ and plotted against $K_0h$
(Fig.~\ref{fig:rhoK0}b), the curves obtained for different thicknesses
(Fig.~\ref{fig:rhoK0}a) collapse onto a single curve. This is an instance of
complete similarity in Barenblatt's sense \cite{barenblatt_scaling_1996}.
The reduced force of \ref{app:forces} depends on the seven parameters $h$, $K_0$,
$\kappa_b$, $p$, $a$, $\epsilon$ and $\lambda_D$ only through two dimensionless
groups: the reduced spontaneous curvature $K_0h$ and the product $G\eta$, where
\begin{equation*}
\eta=\frac{p^2h}{12\,\epsilon\,a^2\kappa_b}
\end{equation*}
is an electro-elastic number comparing the electrostatic energy of the head
groups with the bending energy of the rim. Written with the dipole potential
$\psi_d=p/(a\epsilon)$ of the head-group layer, $\eta=\epsilon\psi_d^{\,2}h/(12\kappa_b)$.
It should not be confused with the electric capillary number of vesicle
electrohydrodynamics, $Ca=\epsilon E_0^2R^3/\kappa$
\cite{vlahovska_electrohydrodynamic_2009}, which compares the stresses of an
applied field $E_0$ with the bending stresses of a vesicle of radius $R$. No
applied field enters $\eta$: it is set by the head-group dipoles themselves, and
its length scale is the radius of curvature of the rim. Hence
$\rho_{\text{eq}}/h=\Phi(K_0h,G\eta)$. For the typical values of
Table~\ref{tab:table3}, $G\eta\simeq1.5\times10^{-3}$. Since $\Phi$ tends to a
finite limit as $G\eta\to0$, the dependence on this group drops out and
\begin{equation*}
\frac{\rho_{\text{eq}}}{h}\simeq\Phi_0(K_0h).
\end{equation*}
The bending modulus drops out with it, because it is then the only modulus left
in the balance. The radius of the pore is thus fixed by geometry alone: it is
the shape of least curvature energy for given $h$ and $K_0$, whatever the
stiffness, the dipole moment and the ionic strength. The values of
$\rho_{\text{eq}}/h$ obtained for $1.5\le h\le2.5$~nm differ by less than
$0.01$, and this small spread comes from $\eta$, which is proportional to $h$.
The potential theory of \ref{app:potential} gives the same collapse. To the
order of Eq.~\eqref{eq:dK0}, the head-group electrostatics enters only through
the shift $\Delta K_0$ of the spontaneous curvature, so that
$\rho_{\text{eq}}/h\simeq\Phi_0\big((K_0+\Delta K_0)h\big)$. The shift
$\Delta\kappa_b$ of the bending modulus scales out together with $\kappa_b$, and
the shift $\Delta\bar\kappa$ of the Gaussian modulus exerts no force, because by
the Gauss--Bonnet theorem the integral of the Gaussian curvature over the rim
does not depend on $\rho$. With $\Delta K_0h\simeq0.04$, the potential theory
shifts the curve of Fig.~\ref{fig:rhoK0}b by this amount along the abscissa,
and the equilibrium radius it predicts lies within $0.03\,h$ of that of the
simple model.

Complete similarity also holds near the threshold $K_0h=1$, where the line
tension of Eq.~\eqref{eq:lambda} below vanishes and the membrane can no longer
close its pores. At large radius the reduced force tends to
$-\pi(1-K_0h)^2+\pi/(2\sigma^2)$, where the first term is the closing force of
the line tension and the second is the opening force due to the curvature of the
rim. Balancing the two gives
\begin{equation*}
\frac{\rho_{\text{eq}}}{h}\simeq\frac{1}{\sqrt2\,(1-K_0h)},\qquad\text{that is}\qquad
\rho_{\text{eq}}\simeq\left(\frac{\pi\kappa_b h}{4\lambda}\right)^{1/2}.
\end{equation*}
The radius therefore diverges as $\lambda^{-1/2}$. The exponent comes from a
regular expansion, as complete similarity requires, and the asymptote is within
$10\%$ of $\Phi_0$ for $K_0h\ge0.5$ (inset of Fig.~\ref{fig:rhoK0}b).

In other words, bare pores, which contain no specialized proteins, form and are
stabilized through a balance between elastic and electrostatic forces. The
bending of the rim acts like a line tension that closes large pores, but it opens
small ones, and the electrostatic forces add a small contribution at small
radius.

At large radius the rim becomes a half-cylinder of radius $h$ and length
$2\pi\rho$, with principal curvatures $1/h$ and $0$. Its bending energy,
$\tfrac{\kappa_b}{2}(1/h-K_0)^2$ per unit area over a width $\pi h$, then grows in
proportion to the length of the edge,
\begin{equation}
\mathcal{E}_b\simeq2\pi\rho\,\lambda+\text{const},\qquad
\lambda=\frac{\pi\kappa_b}{2h}\,(1-K_0h)^2 ,
\label{eq:lambda}
\end{equation}
which is the energy of an edge with line tension $\lambda$. Asgari and Biria
start from the same semicylindrical rim and derive the edge energy from the
interactions between lipids \cite{asgari_free_2015}. The bending force
therefore tends to the constant closing force
$f_b\to-2\pi\lambda=-(\pi^2\kappa_b/h)(1-K_0h)^2$, which reduces to
Eq.~\eqref{fb1} for $K_0=0$.
For $K_0=0$ and $h=2$~nm, $\lambda\simeq(1.6$--$4.7)\times10^{-11}$~N, and the tilt
modulus gives a similar scale, $\sqrt{\kappa_b\kappa_t}\simeq(2.4$--$8.3)\times10^{-11}$~N.
Both are comparable to the edge tensions measured on DOPC vesicles,
$(0.7$--$2.8)\times10^{-11}$~N \cite{karatekin_cascades_2003,portet_new_2010},
and larger by a factor of two or three. This is what one expects when the
Helfrich curvature energy is applied to a rim whose radius of curvature is the
length of a lipid. A negative $K_0$ raises $\lambda$, whereas cone-shaped lipids,
with $K_0>0$, lower it and gather at the edges of pores \cite{sakuma_pore_2010}. In the classical
description of pores \cite{litster_stability_1975,taupin_osmotic_1975}, the
energy $2\pi\rho\lambda-\pi\rho^2\Sigma$ of a pore in a membrane under tension
$\Sigma$ has a maximum at $\rho^\ast=\lambda/\Sigma$, of order $10$~nm for
$\Sigma\simeq10^{-3}$~N\,m$^{-1}$, and no minimum. A constant line tension always
closes the pore and cannot produce an equilibrium. The metastable pore of
nanometer radius found here exists because the bending force grows at small
radius. With the measured edge tensions, the edge energy
$2\pi\rho_{\text{eq}}\lambda$ is $13$--$51\,k_BT$, in the range of the estimate
below. Pores of this kind are seen directly in protein-free bilayers. Near
their melting transition, unmodified planar bilayers show channels of fixed
conductance that open and close like ion channels
\cite{antonov_appearance_1980,gallaher_ion-channel-like_2010}, and lipid membranes
are most permeable at that same temperature \cite{Blicher2009}. A channel of fixed
conductance is a pore of fixed size, like the metastable pore found here. Models
of electroporation obtain a metastable pore by adding to the classical energy an
ad hoc repulsion $(C/r)^4$ between the head groups that line the pore, with the
constant and the power chosen to reproduce the radius $r_m\simeq0.8$~nm inferred
from experiments \cite{neu_asymptotic_1999,glaser_reversible_1988}. Here the
short-range repulsion comes from the bending of the rim itself. The energy of the
metastable pore in that model, $25.6\,k_BT$, also falls within the range
$F_p\simeq23$--$27\,k_BT$ inferred below from flip-flop rates.

From the bending energy above, a toroidal pore of radius
$\rho \sim 0.6h \sim 1.2 \times 10^{-9}$~m costs \cite{boal_mechanics_2012}
\begin{equation*}
\mathcal{E}  \simeq 3.8\, \kappa_b
\simeq 18\text{--}55 \, k_B T_1 ,
\end{equation*}
and up to $5.6\,\kappa_b$ for $K_0=-0.1$~nm$^{-1}$.
($T_1$ is defined in the next section.) Multiplying by Avogadro's number
gives a molar energy of about $45$--$140$~kJ/mol at $300$~K. This is
an overestimate, since the pore can lower its energy by adopting a shape between
a torus and a catenoid ($H=0$), so the true minimum of $\mathcal{E}$ is probably
smaller than this estimate. Once a pore has formed, lipids can
diffuse from the inner to the outer leaflet along its edge, driven by the
difference in thermal agitation between the inside and the outside. In this
process the polar heads never touch the hydrophobic core
\cite{allhusen_ins_2017,anglin_free_2010,contreras_transbilayer_2010,gurtovenko_ion_2007,gurtovenko_molecular_2007}:
they bypass it by moving along the surface of the pore.

The number of pores present at any moment follows from their energy of
formation. If pores of radius $\rho\simeq1.2$~nm occupy sites of area
$A_\circ\simeq\pi(\rho+h)^2$ and have the free energy of formation $F_p$, their
number per unit area is $n_p\simeq A_\circ^{-1}e^{-F_p/k_BT}$. A lipid crosses the
rim, whose length is $\pi h$, by lateral diffusion with
$D\simeq10^{-11}$~m$^2$\,s$^{-1}$ \cite{kornberg_lateral_1971}, so one pore
transfers $\Gamma_p\simeq2\rho D/(ah)\simeq1.9\times10^{7}$ lipids per second in
each direction. The rate at which a given lipid changes leaflet is then
\begin{equation}
k_{\rm ff}=n_p\,\Gamma_p\,a=k_0\,e^{-F_p/k_BT},\qquad
k_0=\frac{2\rho D}{hA_\circ}\simeq3.7\times10^{5}~\text{s}^{-1}.
\label{eq:kff}
\end{equation}
Flip-flop half-times of phosphatidylcholines in fluid vesicles range from
hours \cite{kornberg_inside-outside_1971} to days \cite{marquardt_1h_2017}, that
is, $k_{\rm ff}\simeq10^{-6}$--$3\times10^{-5}$~s$^{-1}$. If pores carry this
flip-flop, then $F_p\simeq23$--$27\,k_BT$. This lies within the range of the
elastic estimate above and is consistent with free-energy calculations, which
find pore-mediated flip-flop rates close to measured ones
\cite{tieleman_lipids_2006,sapay_thermodynamics_2009}.
Because the barrier $E_\ast^\circ$ along the rim (Sec.~\ref{sec:translocation})
is only of order $k_BT$, a lipid crosses the rim by lateral diffusion, in about
$(\pi h)^2/2D\simeq2~\mu$s, and not by an activated jump. Including the Arrhenius
factor $e^{-E_\ast^\circ/k_BT}\simeq0.14$--$0.56$ would lower the inferred $F_p$
by less than $2\,k_BT$. Transient pores are therefore compatible with the
measured flip-flop rates and may explain them. A tension $\Sigma$ lowers $F_p$ by
$\pi\rho^2\Sigma$, which is $5.5\,k_BT$ at $5\times10^{-3}$~N\,m$^{-1}$, close to
lysis, and this raises $k_{\rm ff}$ by a factor of about $240$. Cone-shaped
lipids, which lower the line tension
\cite{karatekin_cascades_2003,sakuma_pore_2010}, raise it further still. In
supported bilayers, pores left where the coverage is incomplete speed up
flip-flop by several orders of magnitude \cite{marquardt_1h_2017}.

For phospholipids, whose large polar heads make a passage through the
hydrocarbon core costly, the spontaneous flip-flop measured in vesicles may thus
be mostly the diffusion of lipids along the rims of rare, short-lived pores, as
already proposed for membranes under tension \cite{hasan_effect_2018}. Lipids
with a small polar head, such as diacylglycerol, ceramide and un-ionized fatty
acids, cross the core directly and much faster
\cite{contreras_transbilayer_2010,kamp_ph_1992}.

\section{\bf Translocation Current through Nanopores}\label{sec:translocation}

\begin{figure}[tbhp]
\centering
\includegraphics[width=.75\linewidth]{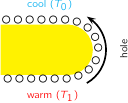}
\caption{Radial section of the membrane near a pore.
An outgoing molecular current results from
the temperature gap, $T_1-T_0 > 0$.}
\label{fig:pore5}
\end{figure}

In this section, we estimate the flux of membrane lipid molecules
through a pore (Fig.~\ref{fig:pore5}).
This flux is induced by the temperature difference between the
inside and the outside of the protocell. A pore lets lipids bypass the large energy barrier of translocation
through the hydrophobic core \cite{liu_12-diacyl-phosphatidylcholine_2005}.
Let $E_\ast^\circ$ be the energy barrier due to the bending
energy and to the electrostatic potential energy, $V$ (we take
$V_{\varphi=\pm\pi/2}=0$). The superscript $\circ$ in $E_\ast^\circ$
refers to the presence of a pore whereas $E_\ast$ denotes
the energy barrier of translocation in the absence of a pore.
The movement of molecules
from the inner leaflet to the outer leaflet is still kinetically
limited by $E_\ast^\circ$. If $a$ denotes the average area occupied
by each polar head, then we have:
\begin{equation*}
  E_\ast^\circ = \max \left(\frac{\kappa_b}{2} (2H-K_0)^2 a + V \right)
\end{equation*}

This maximum is reached at the equator, $\{\varphi = 0\}$:
\begin{equation}
   E_\ast^\circ =
\frac{\kappa_b a}{2} \left( \frac{1}{h} - \frac{1}{\rho} - K_0 \right)^2
+ V_{\varphi = 0}
\label{estar}
\end{equation}
where
\begin{equation*}
  V_{\varphi = 0}  \simeq \frac{p}{\mu} \mathcal{E}_e = \frac{\pi\mu p}{12\epsilon a\rho}
\end{equation*}

To estimate the net flux of membrane molecules along the edges of a
pore, we assume that the average number of molecules per unit area in each
leaflet is $1/a$.
If $\bar{v}_{h1}$ denotes the average velocity of the particles
which are quick enough to cross the energy barrier and fall
into the pore, of radius $\rho$, then the flow of molecules leaving
the inner leaflet and reaching the outer leaflet is:
\begin{equation*}
  j_{m1} = \frac{2\pi\rho \bar{v}_{h1}}{a}
\end{equation*}

As in \cite{attal_thermally_2021}, we use an ideal gas model
to evaluate $\bar{v}_{h1}$ and introduce the following notations:
\begin{eqnarray*}
v_\ast^\circ &=& \sqrt{\frac{2E_\ast^\circ}{m}}
= \sqrt{\frac{2 k_B T_\ast^\circ}{m}} \\
\bar{v}_1 &=& \sqrt{\frac{2 k_B T_1}{m}} .
\end{eqnarray*}
The average velocity, $\bar{v}_{h1}$, of the molecules that
succeed in crossing the barrier is obtained by integrating
the Maxwell-Boltzmann law over the half-line of incoming
radial velocities:
\begin{eqnarray*}
\bar{v}_{h1} &=& \frac{1}{2\bar{v}_1 \sqrt\pi}
\int_{v_\ast^\circ}^{\infty} d v\, v \, \exp(- v^2/\bar{v}_1^2) \\
&=& \frac{\bar{v}_1}{4\sqrt\pi} \int_{(v_\ast^\circ)^2/\bar{v}_1^2}^{\infty}
d s \, e^{-s}
= \frac{e^{- (v_\ast^\circ)^2/\bar{v}_1^2}}{4\sqrt\pi}
\frac{\bar{v}_1^3}{(v_\ast^\circ)^2}
\end{eqnarray*}

Therefore:
\begin{equation*}
j_{m1} = \frac{\sqrt\pi\rho}{2a} \,
\frac{\bar{v}_1^3}{(v_\ast^\circ)^2} \,
e^{- (v_\ast^\circ)^2/\bar{v}_1^2}
\end{equation*}
with
\begin{eqnarray*}
j_m&:=&j_{m1} - j_{m0} \\
&=& \frac{\sqrt\pi \rho }{2 a (v_\ast^\circ)^2}
\left(
\bar{v}_1^3 e^{- (v_\ast^\circ)^2/\bar{v}_1^2}
- \bar{v}_0^3 e^{- (v_\ast^\circ)^2/\bar{v}_0^2}
\right) \\
&=& \sqrt{\frac{\pi k_B}{2m}} \frac{\rho}{a T_\ast^\circ}
\left(
T_1^{3/2} e^{- T_\ast^\circ/T_1}
- T_0^{3/2} e^{- T_\ast^\circ/T_0}
\right) \\
\end{eqnarray*}

If $T_1 > T_0$ then $j_m > 0$: we obtain an outgoing molecular flow. A more elaborate model would change the geometric form factor
$\sqrt{\pi/2}$ and would provide corrections due to molecular
interactions (surface tension), but it would preserve the leading
term $(T^{3/2}/T_\ast^\circ)$ and the exponential factor.
The crossed conductance coefficient of a single pore, $\ell_{m\theta}^\circ$,
is defined as the derivative of $j_m$ with respect to $-1/T_1$:
\begin{equation*}
\ell_{m\theta}^\circ := \frac{\partial j_m}{\partial (-1/T_1)}
= \sqrt{\frac{\pi k_B}{2m}} \frac{\rho}{a T_\ast^\circ}
T_1^{3/2} e^{- T_\ast^\circ/T_1}
\left( \frac 32 T_1 + T_\ast^\circ \right)
\end{equation*}
$\ell_{m\theta}^\circ$ measures the ratio between the flux of
lipid molecules along the edge of a pore and a small difference of
inverse temperature between both sides of the membrane.
$\ell_{m\theta}^\circ$ is positive because the molecular current increases
when the inside becomes warmer.
This should be compared with the expression of the
molecular conductivity per unit area of our model of membranes
without pores (\cite{attal_thermally_2021}, formula 69):
\begin{equation}
\ell_{m\theta} =
\frac{T_\ast \sqrt{k_B T_1}}{4ah\sqrt{2\pi m}}
F(T_\ast/T_1)
\label{lmtheta}
\end{equation}
where
\begin{equation*}
F(x) := \int_1^{+\infty} d s\, (2xs-1) e^{-xs} \sqrt{1-\frac 1s}
\end{equation*}
and $E_\ast=k_B T_\ast\simeq 200$ kJ/mol is the energy barrier of flip-flop
through the hydrophobic layer. If the area occupied by a single pore is
$A_\circ \simeq \pi (\rho + h)^2$, we find that the pore formation
is advantageous for translocation if
\begin{eqnarray}
\nonumber \ell_{m\theta} \pi (\rho+h)^2 &< &\ell_{m\theta}^\circ \\ \nonumber
\frac{(\rho+h)^2}{4h} T_\ast F(T_\ast/T_1)
&<& \rho \frac{T_1}{T_\ast^\circ} e^{-T_\ast^\circ/T_1}
\left( \frac 32 T_1 + T_\ast^\circ \right) \\
\frac{(\rho + h)^2}{4\rho h} \frac{T_\ast}{T_1} F(T_\ast/T_1)
&<& \left( \frac{T_\ast^\circ}{T_1} + \frac 32 \right)
e^{-T_\ast^\circ/T_1}
\label{fofx}
\end{eqnarray}
We now examine this inequality. Both sides are linear-response coefficients, so 
the comparison does not depend on the temperature difference across the membrane.
 $T_1$ here is the absolute temperature of the inner leaflet.
At equilibrium, $\rho \simeq h/2$ and
\begin{equation*}
\frac{(\rho + h)^2}{4\rho h} = \frac 98 .
\end{equation*}
The temperature $T_\ast$ is much higher than the inner temperature,
$T_1$:
\begin{eqnarray*}
115 \text{ kJ/mol} \lesssim &R T_\ast& \lesssim 200 \text{ kJ/mol} \\
14\cdot 10^3 \text{ K} \lesssim &T_\ast& \lesssim 24 \cdot 10^3 \text{ K} \\
273 \text{ K} \lesssim &T_1& \lesssim 373 \text{ K} \\
37.5 \simeq \frac{14000}{373} \lesssim &\frac{T_\ast}{T_1} &
\lesssim \frac{24000}{273} \simeq 88
\end{eqnarray*}
whereas $T_\ast^\circ$ is of the order of a few hundred kelvins.
Indeed, inserting $\sigma=3/2$ into the expression of $\tilde\mu(\sigma)$ in Sec.~\ref{sec:stability}, we obtain:
\begin{equation*}
\mu \simeq 3.3 \frac{ph}{\sqrt a}
\end{equation*}
If $h=2 \cdot 10^{-9}$ m and $\sqrt{a} = 8 \cdot 10^{-10}$ m,
we obtain $h/\sqrt{a} = 2.5$ and $\mu \simeq 8.3\, p$.
Plugging this value of $\mu$ into the expression of $E_\ast^\circ$
(Eq.~\eqref{estar}), with $K_0=0$, we obtain:

\begin{equation*}
\frac{\kappa_b}{12.5} + 8.4\cdot 10^{-22}\text{ J} \lesssim E_\ast^\circ \lesssim \frac{\kappa_b}{12.5} + 3.4\cdot 10^{-21}\text{ J}.
\end{equation*}
Since $\kappa_b$ is between $2\cdot 10^{-20}$ J and $6\cdot 10^{-20}$ J,
we obtain:
\begin{eqnarray*}
2.4 \cdot 10^{-21} \text{ J}
\lesssim &E_\ast^\circ& \lesssim
8.2 \cdot 10^{-21} \text{ J} \\
177 \text{ K} \lesssim &T_\ast^\circ& \lesssim 592 \text{ K} \\
0.47 \simeq \frac{177}{373} \lesssim &\frac{T_\ast^\circ}{T_1} & \lesssim \frac{592}{273} \simeq 2.2
\end{eqnarray*}
The right-hand side of Eq.~\eqref{fofx} is larger than $0.4$ whereas the left
hand side is smaller than $100 F(T_\ast/T_1)$. Thanks to the form
factor $F$, which is much smaller than unity in the range of realistic
temperatures (see Fig.~\ref{fig:Function-F} in \ref{app:translocation}), the inequality (\ref{fofx})
is indeed satisfied, and it still holds once the cost of forming the pores
is included. Pores then occupy only a fraction
$e^{-F_p/k_BT}\simeq2\times10^{-12}$--$10^{-10}$ of the membrane
(Sec.~\ref{sec:stability}). Multiplying the right-hand side by this fraction
gives a value larger than $8\times10^{-13}$, while the left-hand side stays
below $10^{-15}$, roughly a thousand times smaller. In short, \emph{under a
thermal bias, a membrane with nanopores transfers lipids between its leaflets
far faster than a membrane without pores.} Whether the bias is large enough to
reshape a protocell is the subject of Sec.~\ref{sec:drive}.

\section{\bf Discussion}\label{sec:discussion}
\subsection{\bf On the structure and scope of the model}

\paragraph*{Hydrophilic toroidal edge (and metastability)}
The pore edge is taken hydrophilic and toroidal. A bare hydrophobic edge
would expose the hydrocarbon core to water at the oil--water interfacial
tension ($\sim50$~mN\,m$^{-1}$), which costs $\sim$\,$300\,k_BT$ for a nanometer pore, an order of magnitude more
than the $\sim30\,k_BT$ of a hydrophilic toroidal edge. The energy therefore
selects the hydrophilic toroidal geometry. The bending energy, which grows when
$\rho\to0$, fixes the equilibrium at a finite radius. The bare hydrophobic state (the ``hydrophobic defect'') appears only
transiently during formation and closure, and is not the equilibrium structure
\cite{akimov_pore_2017}. The radius we obtain is a \emph{local}, metastable
minimum, and the intact bilayer remains the global minimum. This agrees both
with the metastable $\sim1$~nm pores of Ref.~\cite{melikov_2001} and with the
eventual closure seen in molecular dynamics \cite{akimov_pore_2017}.

\paragraph*{Elastic moduli and explicit interactions}
The moduli $\kappa_b,\kappa_t$ are the elastic coefficients for shape and
tilt at fixed lateral structure, whereas the hydrophobic attraction and
the dipolar repulsion are added to capture the change in head-group
spacing as the pore opens. While the moduli absorb part of these interactions in
principle, the electrostatic force is the \emph{derivative} of the dipolar
energy with respect to $\rho$, which is absent from $\kappa_b,\kappa_t$.
The explicit electrostatic term is therefore not counted twice at leading
order, and in any case it is only a small correction to the bending force
(Sec.~\ref{sec:stability}).

\paragraph*{Singularity at the origin}
The dipolar repulsion diverges as $r\to0$ because the dipoles are treated as
points and their arrangement is assumed to be axially symmetric. In a real
membrane, the finite size of the molecules and the reorientation of individual
dipoles remove this divergence. What matters is that the repulsion increases
steadily as the membrane thins, which drives the opening of the pore. The
singular point itself plays no role, since the metastable pore has a finite
radius.
\paragraph*{Dipole moment and hydration}
The scalar $p$ is the normal projection of the molecular dipole, i.e. the
membrane dipole moment responsible for the membrane dipole potential
(a few hundred mV). Its tangential components average to zero around the
rim by symmetry. Water oriented by the polar heads contributes to this
normal dipole and is included in the effective $p$, which we take from the
measured membrane dipole potential rather than from the bare lipid dipole
\cite{brockman_dipole_1994,mashaghi_hydration_2012,efimova_modulation_2023}.

\paragraph*{Common reference surface}
Elastic deformations are referred to the neutral surface, which lies at the
junction between the head groups and the chains \cite{leikin1996measured}. The
dipoles lie further out, at the surface of the head groups, about $h/2$ from the
neutral surface. We refer both $f_e$ and $f_b$ to the neutral surface of the rim.
The offset of the dipoles changes the radius at which they act, but it has little
effect on the metastable radius because the electrostatic force is itself small.
The potential theory of \ref{app:potential}, which places the dipoles at their
actual distance from the neutral surface, gives an equilibrium radius within
$0.03\,h$ of that obtained here.

\paragraph*{Relation to the volume--area picture}
In the simple volume--area picture of cell division, a protocell divides once
its area has grown large enough compared with its volume. The conveyor belt
helps make this possible: by moving lipids between the leaflets, it lets both
leaflets share the area added by growth, so the area-to-volume ratio can
increase. The two descriptions are therefore complementary, and the pore is the
route by which the area can adjust to the volume quickly enough.
At fixed total area, division also requires the enclosed volume to drop by
about $30\%$, because two spheres with the same total area as one enclose less
volume. A pore of radius $1$~nm lets water and small solutes through, slowly,
since water confined at this scale is very viscous
\cite{mashl_anomalously_2003,neek-amal_commensurability_2016,wu_wettability_2017}, and could
therefore relieve this constraint too. The same pores would also let solutes
escape, and the model cannot tell whether the protocell loses its contents
before its volume has adjusted.

\paragraph*{Origin of the equatorial barrier (Eq.~\eqref{estar})}
The per-molecule translocation barrier is the sum of two terms, the bending
energy density times the molecular area, $\tfrac{\kappa_b}{2}(2H-K_0)^2 a$, and
the dipolar potential $V$. The barrier is highest on the equatorial circle
$\{\varphi=0\}$, where the mean curvature $H=\tfrac12(1/h-1/\rho)$ is extremal.
Evaluating both terms there gives
$E_\ast^\circ=\tfrac{\kappa_b a}{2}\,(1/h-1/\rho-K_0)^2+V_{\varphi=0}$.

\paragraph*{Kinetic prefactor}
The ideal-gas model is used only to estimate the prefactor of the translocation
rate, the frequency at which a lipid attempts to cross the rim. It does not enter
the barrier $E_\ast^\circ$, and the rate is set by the Arrhenius factor
$e^{-E_\ast^\circ/k_BT}$. A solid-like or viscous description, better suited to the
smectic-like membrane, would change the prefactor but not this exponential. A
pore therefore lowers the barrier and accelerates the translocation of lipids
whatever the model of the prefactor.
The ideal-gas model replaces lateral diffusion with ballistic
motion at the thermal speed, about $80$~m\,s$^{-1}$ for a lipid, and so
overestimates the rate at which lipids cross the rim by a factor of
$10^4$--$10^5$ compared with the diffusive rate $D/\pi h$. We therefore use it
only for the comparison of Sec.~\ref{sec:translocation}, where this prefactor
cancels, and take absolute rates from flip-flop experiments
(Sec.~\ref{sec:stability}).

\paragraph*{Validity of the continuum description}
The pore radius is comparable to the length of a lipid, close to the smallest
scale at which continuum elasticity applies. The radius found here agrees with
the metastable pores of radius $\simeq1$~nm observed in planar bilayers
\cite{melikov_2001} and with continuum calculations that resolve the edge
\cite{akimov_pore_2017}. The energy of formation is less reliable, as the
Gaussian term shows (Sec.~\ref{sec:bending}), so we calibrate it against
measured flip-flop rates (Sec.~\ref{sec:stability}) instead of taking it from
the model.
The thermal analysis of Sec.~\ref{sec:drive} does not depend on the pore
model at all. It rests only on heat conduction through the membrane and on the
bending energy of the protocell.

\paragraph*{Alternative routes to division}
Leaflet transfer is not the only route to division. Fatty-acid vesicles fed with
micelles grow into long filaments, because their area increases faster than their
volume, and divide under gentle shear \cite{zhu_coupled_2009}.
Micelles can also make the two leaflets asymmetric. In tubular
surfactant membranes, micelles formed when an alkane is pumped into the solution
create an asymmetry that acts as a spontaneous curvature, and the tubes become
unstable to pearling, breaking up into a string of spheres joined by narrow
necks \cite{chaieb_spontaneous_1998}. Binary vesicles divide under temperature
cycling, through the coupling between spontaneous curvature and phase separation
\cite{jimbo_role_2016}. L-form bacteria proliferate without any division
machinery when membrane synthesis outpaces the growth of the cell volume
\cite{mercier_excess_2013}.
Osmotic stress, membrane instabilities and shear offer further routes
\cite{essig_pump-leak_1968,miele_shape_2022,beltran-heredia_modeling_2017,roy_effect_2022}.
Leaflet transfer plays a part in every route where the new material enters only
one leaflet, and it then decides whether growth is symmetric
(Sec.~\ref{sec:supply}).
In fatty-acid vesicles the transfer is fast and never limiting. In membranes
of double-chain lipids it can limit growth, and then the number of pores
matters.

\subsection{\bf Source and magnitude of the thermal driving}\label{sec:drive}

For the conveyor belt to run, the inner leaflet must be warmer than the
outer one over most of the membrane. A temperature gradient imposed by the
environment, as near a hydrothermal vent, does not do this: it warms the inner
leaflet on one side of the protocell and the outer leaflet on the other. A membrane patch (thickness $d=2h$,
conductivity $k_m$) crossed by an external gradient $\nabla T$ in the
surrounding water (conductivity $k_w$) carries a leaflet-to-leaflet
difference
\begin{equation}
\Delta T_{\text{mem}} \simeq \frac{k_w}{k_m}\,\nabla T\, d\,\cos\theta ,
\label{eq:dTenv}
\end{equation}
the low-conductivity membrane concentrating the gradient, where $\theta$ is the angle between the membrane normal and the gradient.
For vent-scale gradients $\nabla T\sim10^{3}$--$10^{4}$~K\,m$^{-1}$ and
$k_w/k_m\simeq3$, $d\simeq5$~nm, this gives
$|\Delta T_{\text{mem}}|\sim10^{-5}$--$10^{-4}$~K at the two poles, where
$\cos\theta=\pm1$, and less elsewhere. Its sign, however, is opposite on the warm and cold sides of the
protocell. Lipids cross from the inner to the outer leaflet on one side and from
the outer to the inner leaflet on the other, at the same rate, so the number of
lipids in each leaflet stays the same. Lateral diffusion, which mixes each
leaflet of a protocell of radius $1~\mu$m in about a second, also erases the local
excess and deficit that would otherwise build up on the two sides. A steady
ambient gradient therefore gives no net transfer. A protocell placed in warmer
water, as near a hydrothermal vent, has the warmer leaflet on the outside, so any
transfer runs from the outer to the inner leaflet.

Metabolic self-heating would warm the inner leaflet everywhere, but it is negligible. A cell of radius $R$
producing power $Q$ sustains, across its own membrane, the temperature shift
$\Delta T_{\text{mem}}=Q d/4\pi R^2 k_m$ (steady-state heat equation).
Even a generous $Q\sim10^{-11}$~W at $R\sim1~\mu$m yields
$\Delta T_{\text{mem}}\sim10^{-8}$~K, and reaching $1$~mK would demand
$Q\sim10^{-6}$~W, five orders of magnitude beyond what any metabolism would provide~\cite{baffou_critique_2014}.
Self-heating is far too weak to drive the effect, and the environmental gradient of Eq.~\eqref{eq:dTenv}, although some four orders of magnitude larger, gives no net transfer.

\begin{figure}[tbh]
\centering
\includegraphics[width=\linewidth]{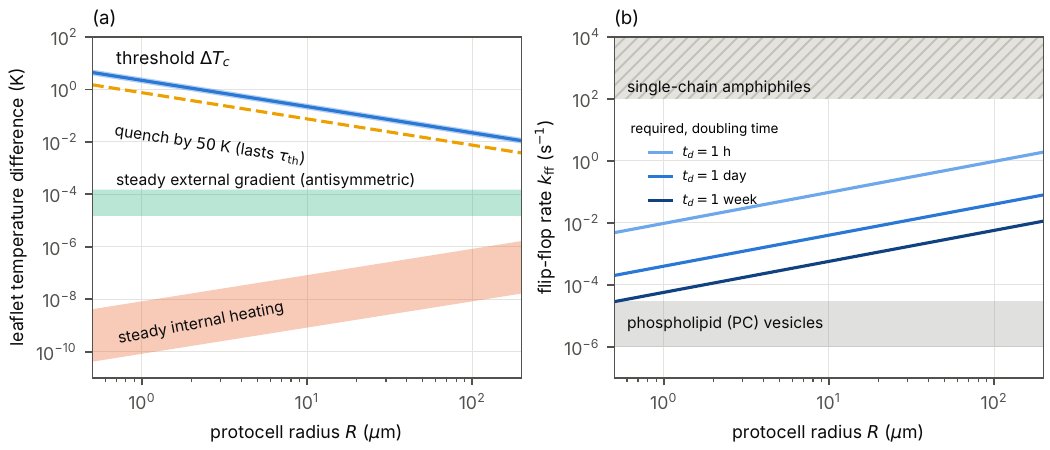}
\caption{(a) Temperature difference between the leaflets needed to reshape a
protocell, $\Delta T_c$ of Eq.~\eqref{eq:dTc} for $2\le q^\ast\le3.5$, compared with
the differences produced by metabolic self-heating
($10^4\le q\le10^6$~W\,m$^{-3}$), by an ambient gradient
($10^3\le\nabla T\le10^4$~K\,m$^{-1}$, maximum over the membrane, antisymmetric
and hence without net transfer) and by a sudden cooling of $50$~K, which lasts
only $R^2/\pi^2D_{\text{th}}$. (b) Flip-flop rate needed for symmetric growth,
Eq.~\eqref{eq:growth}, for doubling times of one hour, one day and one week,
compared with the rates measured in phosphatidylcholine vesicles
\cite{kornberg_inside-outside_1971,marquardt_1h_2017} and with the lower bound for
single-chain amphiphiles \cite{kamp_ph_1992}.}
\label{fig:thresholds}
\end{figure}

Even a uniform temperature difference would be opposed by the leaflets
themselves. The transfer builds up an imbalance between the leaflets, and it
stops when the
difference $\Delta\mu$ between the chemical potentials of a lipid in the two
leaflets balances the thermal bias, $\Delta\mu=Q^\ast\Delta T_{\text{mem}}/T$,
where $Q^\ast=\tfrac32k_BT+E_\ast^\circ$ is the heat of transport of the rim,
obtained by linearizing $j_m$ of Sec.~\ref{sec:translocation} in $T_1-T_0$.
Lipids can also cross the hydrophobic core directly, and the two pathways
then work in parallel. The steady imbalance is set by the average of their heats
of transport, each weighted by its rate ($k_{\rm rim}$ around the rim and
$k_{\rm core}$ across the core),
\begin{equation*}
Q^\ast_{\text{eff}}=\frac{k_{\rm rim}Q^\ast_{\rm rim}+k_{\rm core}Q^\ast_{\rm core}}{k_{\rm rim}+k_{\rm core}}\simeq Q^\ast_{\rm rim}.
\end{equation*}
Since the rim is by far the faster
pathway, this average is essentially the heat of transport $Q^\ast$ of the rim.
Direct crossing of the core has a much larger heat of transport, of order
$E_\ast$, but it is too slow to amplify the thermal bias when pores are
present.
Budding a sphere of radius $R$ into two spheres with the same total area requires
the transfer of $\delta N=4\pi(\sqrt2-1)d_nR/a$ lipids, where $d_n\simeq3$~nm is
the distance between the neutral surfaces of the two leaflets. The transfer
works against a bending energy that rises from $8\pi\kappa$ to $16\pi\kappa$,
where $\kappa=2\kappa_b$ is the bending modulus of the bilayer
\cite{svetina_membrane_1989,seifert_configurations_1997}. The mean difference of
chemical potential to overcome is
$\Delta\mu_c\simeq8\pi\kappa/\delta N=2\kappa a/[(\sqrt2-1)d_nR]\simeq0.02\,k_BT\,(R/1~\mu\text{m})^{-1}$,
where $R/1~\mu$m is the radius of the protocell in micrometers,
and the thermal bias can reshape the protocell only if
\begin{equation}
\Delta T_{\text{mem}}>\Delta T_c=\frac{\Delta\mu_c\,T}{Q^\ast}
\simeq\frac{6~\text{K}}{q^\ast}\left(\frac{R}{1~\mu\text{m}}\right)^{-1},
\label{eq:dTc}
\end{equation}
with $q^\ast=Q^\ast/k_BT\simeq2$--$3.5$, that is, $\Delta T_c\simeq2$--$3$~K for
$R=1~\mu$m (Fig.~\ref{fig:thresholds}a).
At $R=1~\mu$m, $\delta N\simeq2.4\times10^4$ lipids, about $0.1$--$0.2\%$ of each
leaflet. This estimate of $\Delta\mu_c$ assumes that the volume can adjust
freely. If the volume cannot decrease, the leaflets must stretch to take up the
imbalance, the required $\Delta\mu$ is larger, and $\Delta T_c$ is only a lower
bound. Neither self-heating nor the ambient gradient comes close. A sudden
cooling of the surroundings by $\Delta T_0$ does make the inner leaflet warmer
everywhere, but only for the thermal relaxation time
$R^2/\pi^2D_{\text{th}}\simeq1~\mu$s at $R=1~\mu$m, and only by
$\Delta T_{\text{mem}}\simeq(k_w/k_m)(d/R)\,\Delta T_0\simeq10^{-2}\Delta T_0$.
Temperature differences alone therefore cannot drive the conveyor belt far
enough to reshape a protocell.

Finally, dividing one sphere into two at fixed volume requires the area to grow
by $\sim26\%$, while area-difference elasticity sustains a leaflet imbalance of
only a few percent before budding. The conveyor belt therefore acts
incrementally, biasing the leaflet areas and driving the shape change, rather
than transferring an entire monolayer.

\subsection{\bf Driving by an asymmetric supply of lipids}\label{sec:supply}

Growth itself supplies a driving force of the right size when new amphiphiles
enter only one leaflet. Fatty-acid vesicles fed with micelles take the new
molecules into their outer leaflet \cite{zhu_coupled_2009,chen_membrane_2004},
whereas a protocell that makes its amphiphiles inside, as L-form bacteria do
without any division machinery \cite{mercier_excess_2013}, adds them to its inner
leaflet. The receiving leaflet becomes crowded, and the conveyor belt carries
lipids to the other leaflet for as long as growth keeps renewing the imbalance.
If the amphiphile content grows at the relative rate $r$ and all new molecules
enter the inner leaflet, symmetric growth requires a net transfer of $rN$ lipids
per unit time, where $N$ is the number of lipids per leaflet. The pores sustain
this transfer with the imbalance $\Delta\mu_s=k_BT\,r/k_{\rm ff}$. If
$\Delta\mu_s$ exceeds $\Delta\mu_c$, the inner leaflet relieves its excess area by
budding inward, and the protocell invaginates instead of growing outward.
Transfer keeps up with growth when
\begin{equation}
\frac{k_{\rm ff}}{r}>\frac{k_BT}{\Delta\mu_c}
=\frac{(\sqrt2-1)\,k_BT\,d_nR}{2\kappa a}
\simeq50\left(\frac{R}{1~\mu\text{m}}\right).
\label{eq:growth}
\end{equation}
For $R=1~\mu$m and doubling times between one hour and one week, the required
$k_{\rm ff}$ is $6\times10^{-5}$--$10^{-2}$~s$^{-1}$ (Fig.~\ref{fig:thresholds}b),
higher than the $10^{-6}$--$3\times10^{-5}$~s$^{-1}$ measured in
phosphatidylcholine vesicles. A phospholipid protocell that grows from the
inside therefore needs more pores than a pure phosphatidylcholine membrane
provides. Lowering $F_p$ by $0.6$--$9\,k_BT$ would close this gap, and tension or
cone-shaped lipids can lower it by that much (Sec.~\ref{sec:stability}).
Single-chain amphiphiles flip within milliseconds \cite{kamp_ph_1992} and satisfy
Eq.~\eqref{eq:growth} by many orders of magnitude without any pores. In a
population of protocells of different compositions, those whose membranes form
pores more easily can grow faster while keeping their leaflets balanced. Faster
growth leads to faster division only if it is followed by the shape instability
that divides the protocell, which we do not model here
\cite{attal_thermally_2021,zhu_coupled_2009}.

\section{\bf Conclusion and Perspectives}\label{sec:conclusion}

Unlike modern cell division, protocell division must have relied on the
physicochemical properties of lipid vesicles, triggered by environmental
perturbations or by spontaneous membrane instabilities such as budding. Without
protein-based division systems, protocells could still grow, divide and
propagate through simple mechanisms. In this work, we used basic principles of
elasticity, electrostatics, non-equilibrium thermodynamics and potential theory
to investigate how the spontaneous nucleation of pores could contribute
to the budding and fission of protocells. The pores are the site of what we
call the ``conveyor belt effect'': lipids are carried from one monolayer to the
other under the effect of a difference between the leaflets, such as a
temperature difference or an asymmetric supply of lipids, without crossing
the hydrophobic core of the bilayer.
The bending of the rim, with a small contribution from the dipolar interactions of head-groups, selects the size of the pore, whose diameter is of the order of the lipid bilayer thickness. We also found that the temperature difference that can be sustained between the leaflets is far too small to reshape a protocell, whereas an asymmetric supply of lipids during growth can drive the conveyor belt. Pores keep the growth of a protocell symmetric when the flip-flop rate exceeds the relative growth rate by a factor of about $50\,(R/1~\mu\text{m})$.
The line tension that follows from the bending of the rim has the same order
of magnitude as measured edge tensions. Membrane tension, composition and
closeness to the melting transition change the energy of formation of the pores
by several $k_BT$, and hence the rate of transfer by orders of magnitude.
Measuring flip-flop in growing vesicles of mixed composition, under controlled
tension and near the melting transition, would test the predicted link between
the number of pores and the symmetry of growth. If phospholipid flip-flop is carried by pores, its rate should follow the
passive permeability of the membrane to small ions when the tension, the
thickness or the temperature is varied, since both pass through the same pores.

Our model, whose main results are summarized in table~\ref{tab:table3} in
\ref{app:results}, also predicts that the diameter of a metastable pore is about half the thickness
of the bilayer, $\rho_{\text{eq}}\simeq(0.5$--$0.6)\,h$.

Near the melting transition, lipid bilayers are much thinner and more
compressible than far from it \cite{nagle_structure_2000}. This is probably why
membranes are most permeable there: forming a pore costs less energy, and the
critical thickness that precedes pore formation depends strongly on the area per
molecule.
The pores studied in this work form spontaneously, without an external bias. In
this they differ from the pores opened by an intense electric field during
electroporation, observed in experiments \cite{melikov_2001} and in simulations
\cite{bockmann_kinetics_2008}, but resemble the lipid channels observed close to
the melting transition
\cite{antonov_appearance_1980,antonov_soft_2005,seeger_domain_2005,gallaher_ion-channel-like_2010}.

\appendix
\section{\bf Main results}\label{app:results}
Our results are summarized in  table~\ref{tab:table3}.

\begin{table*}[tbh!]
\caption{\label{tab:table3}Parameters used in this work and main results.}
\vspace{6pt}
\begin{ruledtabular}
\small\begin{tabular}{>{\raggedright\arraybackslash}p{0.34\linewidth}c>{\raggedright\arraybackslash}p{0.28\linewidth}>{\raggedright\arraybackslash}p{0.16\linewidth}}
Parameter & Symbol & Physical Range or Value&Reference\\ \hline
Length of the hydrophobic tails & $h$ & $(1.75\text{--}2.5) \cdot 10^{-9}$ m & \cite{nagle_structure_2000}\\
 Electric permittivity & $\e$ & $4.4 \cdot 10^{-11}$ F/m
& \cite{gramse_nanoscale_2013} \\
Bending modulus of a single layer & $\k_b$ & $(2\text{--}6) \cdot 10^{-20}$ J
& \cite{rawicz_effect_2000}\\
Tilt modulus & $\k_t$ & $(30\text{--}115)\cdot 10^{-3}$ N/m
& \cite{wang_determining_2016}\\
Spontaneous curvature of a single layer & $K_0$ & $-0.1$ to $0$ nm$^{-1}$ & \cite{kollmitzer2013monolayer}\\
Area per lipid molecule & $a$ & $(4.1\text{--}7.2)\cdot10^{-19}$ m${}^2$
& \cite{nagle_structure_2000} \\
Surface tension coefficient & $\g$ &$(10^{-5}\text{--}10^{-3})$ N/m
& \cite{karatekin_cascades_2003,levadny_rate_2013} \\
Dipole moment of the hydrophilic head & $p$ & $(3.3\text{--}6.6)\cdot 10^{-30}$ Cm
& \cite{brockman_dipole_1994,mashaghi_hydration_2012} \\
Flip-flop rate in PC vesicles & $k_{\rm ff}$ & $10^{-6}\text{--}3\cdot 10^{-5}$ s$^{-1}$ & \cite{kornberg_inside-outside_1971,marquardt_1h_2017}\\
\hline
Internal temperature & $T_1$ & $(273\text{--}373)$ K & \cite{attal_thermally_2021} \\
Energy barrier of translocation without pore & $k_B T_\ast$ &
$(19\text{--}33) \cdot 10^{-20}$ J &  \cite{attal_thermally_2021}\\
\hline
Electro-elastic number, $p^2h/(12\e a^2\k_b)$ & $\eta$ & $\simeq 6\cdot10^{-3}$ ($10^{-3}\text{--}6\cdot10^{-2}$) & This work\\
Equilibrium radius of a pore & $\rho_{\text{eq}}$ & $\simeq (0.47\text{--}0.63)\,h$ ($2\rho_{\text{eq}}\simeq 1.8\text{--}3.2\cdot 10^{-9}$ m) & This work \\
Energy barrier of translocation through a pore & $k_B T_\ast^\circ$ &
$(2.4\text{--}8.2) \cdot 10^{-21}$ J & This work\\
Free energy of formation of a pore & $F_p$ & $23\text{--}27\,k_BT$ & This work\\
Threshold leaflet temperature difference, $R=1\,\mu$m & $\Delta T_c$ & $2\text{--}3$ K & This work\\
Condition for symmetric growth & $k_{\rm ff}/r$ & $>50\,(R/1\,\mu\text{m})$ & This work\\

\end{tabular}
\end{ruledtabular}
\end{table*}

\section{\bf Molecular Crowding Around the Equator}\label{app:crowding}

Near the pore, the curvature of the membrane crowds the hydrophobic tails
inside the torus and splays the hydrophilic heads apart. Here we compute the density of membrane molecules as a functional
of the generating curve of the pore, in polar coordinates.
Until now, we have supposed that this generating curve was
a semicircle. However, the tails of the membrane molecules
converge to the center of this semicircle and repel one another.
When the tail of a fixed molecule reaches its maximal extension,
the tail of another molecule must retract due to steric interactions.

Suppose that the profile of the pore is the union of two
parallel half-lines $\{z = \pm h ; r \geq \rho +h\}$, separated by
a distance $2h$, and an almost semicircular curve parametrized by
$r(\theta)$, for $\theta \in [-\pi/2 , +\pi/2]$,
with $r(\pm\pi/2) = h$.
We suppose that each hydrophobic tail occupies a fixed average volume,
\bea
V_{\text{tail}} &\simeq ha .
\eea
Using Guldin's Theorem \cite{berger_differential_1988_fr}, we obtain the
(hydrophilic) area, $\d A$, and the (hydrophobic) volume, $\d V$,
of the portion of the membrane contained between the angles
$\theta$ and $\theta + \d\theta$:
\bea
\d A &= 2\pi (\rho + r_0 -r(\theta) \cos\theta)
r(\theta) \, \d\theta \\
\d V &= 2 \pi \left( \rho + r_0 -\frac 23 r(\theta) \cos\theta \right)
\frac 12 r(\theta)^2 \, \d\theta
\eea
where $r_0 = r(\theta=0)$.
The area per molecule at latitude $\theta$, denoted $a_{\rm rim}(\theta)$,
is the ratio of these two measures, multiplied by the volume of
a half tail:
\bea
a_{\rm rim}(\theta) &:=
\frac{V_t}{2} \frac{\d A}{\d V} = \frac{ha}{r(\theta)}
\left( \frac{\rho + r_0 - r(\theta) \cos\theta}%
{\rho + r_0 - \frac 23 r(\theta) \cos\theta} \right) .
\eea
The factor $1/2$ ensures the continuity of $a_{\rm rim}$ at
$\theta = \pm\pi/2$, with the boundary conditions
\bea
a_{\rm rim}(\pm\pi/2) =a
\quad & \text{and} \quad
r(\pm\pi/2) = h .
\eea
In the case of a torus, $r(\theta) = r_0 = h$ is a constant
and we obtain:
\bea
a_{\rm torus}(\theta) &=
a \, \frac{\rho+h\left(1-\cos\theta\right)}%
{\rho+h\left( 1-\frac 23 \cos\theta \right)} .
\eea
The minimum of $a_{\rm torus}$ is reached at $\theta = 0$:
\bea
a_{\rm torus}^{\min}
&= a_{\rm torus}(0)
= \frac{a}{1+h/3\rho}  .
\eea
For large pores, $\rho \gg h$ and
$a_{\rm torus}^{\min} \simeq a(1-h/3\rho)$.
We conclude from this simple computation that sufficiently large
toroidal pores have a slightly higher density of molecules near their
equatorial circle, which goes with the higher curvature energy density in
this region. This is the opposite of models that allow a hydrophobic pore,
in which the hydrophilic heads are absent near the equatorial circle and the
hydrophobic tails are folded \cite{akimov_pore_2017}. Our assumption that $a_{\rm rim}$
is continuous excludes such pores, although both are physically reasonable.
This overcrowding creates an energy barrier near the equatorial circle.
If $\g$ denotes the surface tension modulus for a single layer,
this energy barrier is of the order $\g a h/3\rho$.
Instead of imposing a circular shape, with $r(\theta)=h$,
we can impose a uniform area per molecule, with $a_{\rm rim}(\theta)=a$,
and obtain an elliptic profile for large pores $(\rho \gg h>r_0)$:
\bea
r(\theta) &= h
\left( \frac{\rho + r_0 - r(\theta) \cos\theta}%
{\rho + r_0 - \frac 23 r(\theta) \cos\theta} \right)
\simeq h \left( 1 - \frac{r(\theta)\cos\theta}{3(\rho+r_0)}
\right) \\
&\simeq \frac{h}{1+\frac{h}{3(\rho+r_0)}\cos\theta} .
\eea
This is the equation of an ellipse of parameter $h$
and eccentricity $h/3(\rho+r_0)$. Moreover, we have
$r_0 \simeq h(1-h/3\rho)$. In conclusion, large pores can have
a uniform density of polar heads and an elliptic profile
which lowers the energy barrier for the translocation
process by reducing the equatorial overcrowding.

\section{\bf Electric and Bending Forces in the Nanopore}\label{app:forces}

The two integrals entering the effective dipole are elementary. Writing
$\cos\theta=(\s^2+1-\Delta_\s)/(2\s)$ with $\Delta_\s=\s^2-2\s\cos\theta+1$, one obtains
the closed forms
\begin{widetext}
\bea
\mu_1(\s) &:= \int_{-\pi/2}^{\pi/2}\frac{(\s-\cos\theta)\cos\theta}{\Delta_\s}\,\d\theta
= \frac1\s + \frac{\pi}{2\s^2} + \frac{\s^2+1}{\s^2}\arctan\frac1\s ,\\
J(\s) &:= \int_{-\pi/2}^{\pi/2}\frac{\cos^2\theta}{\Delta_\s}\,\d\theta\\
&= \frac{1}{4\s^2}\left[\frac{(\s^2+1)^2\big(\pi+4\arctan\frac1\s\big)}{\s^2-1}
-(\s^2+1)\pi-4\s\right],
\eea
\end{widetext}
both of which vanish as $\s\to\infty$ (the rim dipoles recede from the
center). The incompressibility-corrected intensity is
$\mt(\s)=\mu_1(\s)+\tfrac13 J(\s)$. Including the Debye screening of the
near-neighbor dipole sum (Sec.~\ref{sec:stability}) through the factor
$G(\lambda_D)=(6/\pi^2)\,\mathrm{Li}_2\!\big(e^{-\sqrt a/\lambda_D}\big)
\simeq0.25$ at $\lambda_D=0.8$~nm, the dipolar force is
\bea
f_e = G(\lambda_D)\,\frac{\pi p^2}{12\e a^2}\left(\frac{\mt^2}{\rt^2}
- \frac{2\mt}{\rt}\frac{\p\mt}{\p\rt}\right),\qquad \rt=\s-1 .
\eea

Similarly, using the indefinite integral
\begin{widetext}
\bea
\int \frac{\cos^2\theta}{(\s-\cos\theta)^2}\,\d\theta \nonumber
=
\eea
\end{widetext}

\begin{widetext}
\bea
 \theta - \frac{2\s(\s^2-2)}{(\s^2-1)^{3/2}}
\arctan
\left(
\sqrt{\frac{\s+1}{\s-1}} \tan \left(\frac{\theta}{2}\right) \right)
+ \frac{\s^2}{\s^2-1} \left( \frac{\sin\theta}{\s-\cos\theta}\right)
+ \cst
\eea
\end{widetext}
we get the bending force. With the standard Helfrich energy
$\tfrac{\k_b}{2}(2H-K_0)^2$ (Sec.~\ref{sec:bending}), the spontaneous curvature
$\hat K_0\equiv K_0 h$ adds a linear and a quadratic term:

\begin{widetext}
\bea
f_b(\s) &= \frac{\pi\k_b}{h}
\left[\,g_b(\s) + 2\pi \hat K_0 - \pi \hat K_0^2\,\right],\qquad\\
g_b(\s) &= \frac{2\s}{\s^2-1}
- \frac{4\s(\s^2-2)}{(\s^2-1)^{3/2}} \,
\arctan \sqrt{\frac{\s+1}{\s-1}}
\xra[\s\to +\infty]{} -\pi .
\eea
\end{widetext}
The equilibrium $f_e+f_b=0$, equivalently
$G(\lambda_D)\,\eta\,g_e(\s)+g_b(\s)+2\pi \hat K_0-\pi \hat K_0^2=0$ with
$\eta=p^2h/(12\e a^2\k_b)\simeq6\times10^{-3}$ for the typical values of Table~\ref{tab:table3} (between $10^{-3}$ and $6\times10^{-2}$ over its ranges) and
$g_e=\mt^2/\rt^2-2(\mt/\rt)\,\mt'$, is solved numerically. For $K_0=0$ and $\lambda_D=0.8$~nm it gives $\s_{\text{eq}}\simeq1.61$ ($\rho_{\text{eq}}\simeq1.22$~nm for $h=2$~nm); without the electrostatic term the bending force vanishes at $\s\simeq1.60$. Over the physical range $K_0\simeq-0.1$ to $0$~nm$^{-1}$ and the ranges of Table~\ref{tab:table3}, $\s_{\text{eq}}\simeq1.47$--$1.63$ and $\rho_{\text{eq}}\simeq0.9$--$1.6$~nm, which corresponds to a metastable pore of diameter $2\rho_{\text{eq}}\simeq1.8$--$3.2$~nm.

\section{ \bf Translocation through a pore}\label{app:translocation}
\begin{figure}[tbh!]
\centering
\includegraphics[width=80mm]{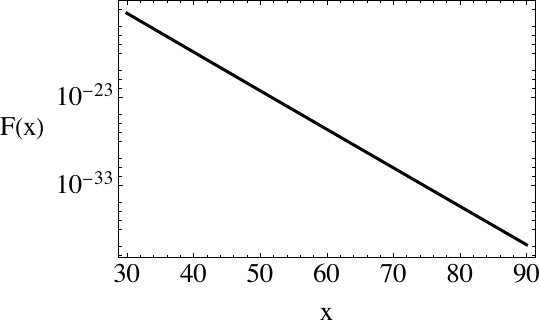}
\caption{Form factor $F(x)$ in the physical range of $x=T_\ast/T_1$.}
\label{fig:Function-F}
\end{figure}

The form factor $F(x)$ of Eq.~\eqref{lmtheta} is plotted in
Fig.~\ref{fig:Function-F} over the physical range of $x=T_\ast/T_1$.

Since $F(x)$ is very small in this range, the left-hand side of
Eq.~\eqref{fofx} is negligible and the inequality holds. A membrane with pores
therefore transfers lipids more efficiently than an intact membrane.

\section{\bf Potential theory of the head-group layer}\label{app:potential}

In Sec.~\ref{sec:stability} the head groups of the rim are represented by
effective dipoles, and those of the two flat leaflets are left out. This raises
two questions. The field of the rim dipoles reaches into the water, where the
ions screen it, and the flat leaflets carry dipoles of the same density, whose
field could either add to that of the rim or cancel it. To answer both, we treat
the head groups as a continuous dipole layer covering the whole boundary of the
hydrocarbon core, flat leaflets and rim alike, and apply an exact theorem of
potential theory. We first show that this layer produces no field outside
itself, so that ionic screening plays no role. We then compute the energy stored
inside the layer, which shifts the elastic constants of the monolayer, and
compare the resulting equilibrium radius with that of Sec.~\ref{sec:stability}.

The hydrocarbon core $C$ of a membrane with a pore is the slab $|z|<h$ with the
pore cut out. Its boundary $S$, where the head groups lie,
consists of the planes $z=\pm h$ for $r\geq c$ and of the inner half of the torus
$r=c-h\cos\theta$, $z=h\sin\theta$, $|\theta|\leq\pi/2$, with $c=\rho+h$. Each
lipid carries a normal dipole $p$ over the area $a$, so $S$ carries the dipole
density $P_s=p/a$ along the unit normal $\mathbf n$ pointing from the core into the
water. The potential of this double layer at a point $\mathbf x$ is
\begin{equation}
\phi(\mathbf x)=\frac{P_s}{4\pi\epsilon}\int_S
\frac{\mathbf n(\mathbf y)\cdot(\mathbf x-\mathbf y)}{|\mathbf x-\mathbf y|^3}\,dA_{\mathbf y}
=-\frac{P_s}{4\pi\epsilon}\,\Omega(\mathbf x),
\label{eq:dlpot}
\end{equation}
where $\Omega(\mathbf x)$ is the solid angle subtended by $S$ at $\mathbf x$, counted
with the orientation of $\mathbf n$
\cite{kellogg_foundations_1929,durand_fonctions_1955},
\cite[chap.~VI]{durand_electrostatique_1964}. By Gauss's
theorem, $\Omega=4\pi$ in the core and $\Omega=0$ in the water; the cylinder $r=R$
that closes $S$ at infinity subtends a solid angle of order $4\pi h/R$, which
vanishes as $R\to\infty$. The potential is therefore uniform in each region and
jumps by $P_s/\epsilon$ across the layer, and the field vanishes everywhere outside
the layer. For the parameters of Table~\ref{tab:table3}, $P_s/\epsilon\simeq0.18$~V.
Seen from the center of the pore, the rim alone subtends the solid angle
$4\pi h/\sqrt{h^2+c^2}$, and the two leaflets subtend the same solid angle with
the opposite sign, because both are bounded by the circles $r=c$, $z=\pm h$.
The effective dipoles of Sec.~\ref{sec:stability}, which are defined from the
potential of the rim at the center of the pore, therefore describe the rim
alone, and the field of the rim is in fact compensated by that of the flat
leaflets.

The electrostatic energy is therefore confined to the layer. We represent each
lipid by charges $-q$ and $+q$ at distances $\ell_1$ and $\ell_1+\delta$ from the
neutral surface, with $q\delta=p$. At distance $u$ the area per lipid is
$a(1+2Hu+Ku^2)$, where $H$ and $K$ are the mean and Gaussian curvatures of the
neutral surface and $H>0$ when the surface bends away from $\mathbf n$. The
field between the charges is $q/[\epsilon a(1+2Hu+Ku^2)]$, and the energy per lipid
is
\begin{equation}
w=\frac{q^2}{2\epsilon a}\int_{\ell_1}^{\ell_1+\delta}\frac{du}{1+2Hu+Ku^2}.
\label{eq:wdl}
\end{equation}
To second order in the curvatures, the integrand is
$1/(1+2Hu+Ku^2)\simeq1-2Hu+(4H^2-K)\,u^2$. Its integral over the layer involves
the mean distance $\ell_m=\ell_1+\delta/2$ and the mean square distance
$\ell_2^{\,2}=\ell_1^2+\ell_1\delta+\delta^2/3$ of the layer from the neutral
surface, $\int_{\ell_1}^{\ell_1+\delta}u\,du=\delta\,\ell_m$ and
$\int_{\ell_1}^{\ell_1+\delta}u^2\,du=\delta\,\ell_2^{\,2}$. Dividing $w$ by the
area $a$ of a lipid on the neutral surface and using $q\delta=p$, we obtain the
energy per unit area
\begin{equation}
f_{\rm el}=\frac{w}{a}=W_0\left[1-2H\ell_m+\left(4H^2-K\right)\ell_2^{\,2}\right],
\qquad W_0=\frac{p^2}{2\epsilon a^2\delta}.
\label{eq:fel}
\end{equation}
The elastic energy of a single layer,
$\tfrac{\kappa_b}{2}(2H-K_0)^2+\bar\kappa K=2\kappa_bH^2-2\kappa_bK_0H+\bar\kappa K
+\tfrac{\kappa_b}{2}K_0^2$, has the same form. Comparing the coefficients of
$H$, $H^2$ and $K$ with those of Eq.~\eqref{eq:fel}, we find that the head-group
electrostatics shifts the elastic constants of a single layer by
\begin{equation}
\Delta K_0=\frac{W_0\,\ell_m}{\kappa_b},\qquad
\Delta\kappa_b=2W_0\,\ell_2^{\,2},\qquad
\Delta\bar\kappa=-W_0\,\ell_2^{\,2}.
\label{eq:dK0}
\end{equation}
The shift of $K_0$ is positive because the field energy decreases when the outer
charges spread apart, as for charged membranes \cite{winterhalter_effect_1988}.
With $\delta=0.45$~nm (the distance between phosphate and choline),
$\ell_1=0.2$--$0.4$~nm and the values of $p$ in Table~\ref{tab:table3}, we find
$W_0\simeq0.7$--$2.7$~mN\,m$^{-1}$, $\Delta K_0\simeq0.007$--$0.04$~nm$^{-1}$ and
$\Delta\kappa_b\leq0.05\,\kappa_b$. The sign of $\Delta\kappa_b$ depends on how
the head groups are modeled, but $\kappa_b$ scales out of the equilibrium radius
(Sec.~\ref{sec:stability}) and enters it only through $\Delta K_0$. Because the
rim is curved on the scale of $\delta$, we also compute its energy from
Eq.~\eqref{eq:wdl} without expanding,
$E_{\rm el}(\rho)=W_0\int_{\rm rim}\big[\delta^{-1}\!\int du/(1+2Hu+Ku^2)-1\big]\,dA$,
using the principal curvatures $1/h$ and $-\cos\theta/(c-h\cos\theta)$. Adding
$-dE_{\rm el}/d\rho$ to the bending force gives $\rho_{\text{eq}}\simeq1.28$~nm
for $K_0=0$ and $h=2$~nm ($1.22$--$1.38$~nm over the same ranges), compared with
$1.25$~nm from Eq.~\eqref{eq:dK0}, $1.22$~nm with the effective dipoles of
Sec.~\ref{sec:stability} and $1.20$~nm with bending alone.

Because lipids are conserved at the neutral surface, the dipole density per unit
area of the layer varies along the rim by up to $|2H\ell_m|\simeq17\%$. This
varying part produces a weak external field, whose energy is second order in the
variation and amounts to about one per cent of the local energy. An exact
treatment would expand the varying density in the toroidal harmonics
$P_{n-1/2}(\cosh\xi)$ and $Q_{n-1/2}(\cosh\xi)$ \cite{morse_methods_1953}, which
is not needed at this level of accuracy.

\let\c\KERNc \let\d\KERNd \let\i\KERNi \let\o\KERNo \let\b\KERNb \let\a\KERNa \let\k\KERNk

\section*{CRediT authorship contribution statement}
\textbf{Sahraoui Chaieb:} Conceptualization, Methodology, Formal analysis,
Investigation, Software, Visualization, Writing -- original draft, Writing --
review \& editing.
\textbf{Romain Attal:} Conceptualization, Formal analysis, Writing -- original
draft.

\section*{Declaration of competing interest}
The authors declare that they have no known competing financial interests or
personal relationships that could have appeared to influence the work reported
in this paper.

\section*{Data availability}

The Mathematica and Fortran scripts that produce the numerical values and Figs.~\ref{fig:sigma}, \ref{fig:rhoK0} and \ref{fig:thresholds} are available from the corresponding author upon request.

\section*{Acknowledgements}
S.C. thanks the Japan Society for the Promotion of Science (JSPS) for financial
support through a JSPS Invitational Fellowship for Research in Japan
(Fellowship ID~L17534).
\bibliographystyle{elsarticle-num}
\bibliography{JMPS-biblio-1}
\end{document}

%% file: fig_pores.tex
% Figure 1: the three pore topologies discussed in the text (meridian sections).
% Requires \usepackage{tikz} and \usetikzlibrary{arrows.meta,decorations.pathreplacing}.
\begin{tikzpicture}[x=1cm,y=1cm,
  core/.style={fill=orange!55,draw=none},
  heads/.style={draw=cyan!70!blue,line width=2.4pt,line cap=round},
  lab/.style={font=\footnotesize},
  small/.style={font=\scriptsize}]
\def\W{2.35}   % half-width of each panel
\def\h{0.50}   % monolayer hydrophobic thickness
\def\r{0.42}   % pore radius
% ---------------- (a) hydrophilic toroidal pore ----------------
\begin{scope}[shift={(0,0)}]
  \foreach \s in {1,-1}{
    \begin{scope}[xscale=\s]
      \fill[core] (\W,\h) -- (\r+\h,\h) arc[start angle=90,end angle=270,radius=\h] -- (\W,-\h) -- cycle;
      \draw[heads] (\W,\h) -- (\r+\h,\h) arc[start angle=90,end angle=270,radius=\h] -- (\W,-\h);
    \end{scope}}
  % transfer along the rim, inner (bottom) to outer (top) leaflet
  \draw[-{Stealth[length=5pt]},line width=0.9pt,black!80]
     (\r+\h,0) ++(245:\h+0.22) arc[start angle=245,end angle=115,radius=\h+0.22];
  \draw[black!50,dashed,line width=0.4pt] (-\r,0) -- (-\r,-\h-0.42) (\r,0) -- (\r,-\h-0.42);
  \draw[{Stealth[length=4pt]}-{Stealth[length=4pt]},black!70] (-\r,-\h-0.35) -- node[below,small]{$2\rho$} (\r,-\h-0.35);
  \draw[decorate,decoration={brace,amplitude=3pt},black!70] (\W+0.08,\h) -- node[right,small,xshift=2pt]{$2h$} (\W+0.08,-\h);
  \node[small,anchor=south] at (1.45,\h+0.06) {outer leaflet};
  \node[small,anchor=north] at (1.45,-\h-0.06) {inner leaflet};
  \node[lab] at (0,1.35) {(a) hydrophilic toroidal pore};
\end{scope}
% ---------------- (b) hydrophobic pore ----------------
\begin{scope}[shift={(5.6,0)}]
  \foreach \s in {1,-1}{
    \begin{scope}[xscale=\s]
      \fill[core] (\r+0.25,-\h) rectangle (\W,\h);
      \draw[heads] (\W,\h) -- (\r+0.25,\h);
      \draw[heads] (\W,-\h) -- (\r+0.25,-\h);
      \draw[black!45,dashed,line width=0.5pt] (\r+0.25,\h) -- (\r+0.25,-\h);
    \end{scope}}
  \node[small,align=center] at (0,0) {water};
  \node[small,anchor=north] at (1.45,-\h-0.06) {tails exposed at the wall};
  \node[lab] at (0,1.35) {(b) hydrophobic pore};
\end{scope}
% ---------------- (c) fenestration of a Golgi cisterna ----------------
\begin{scope}[shift={(11.2,0)}]
  \def\r{0.30}
  \def\H{0.62}  % half-distance between the two membranes of the cisterna
  \foreach \s in {1,-1}{
    \begin{scope}[xscale=\s]
      \draw[draw=cyan!70!blue,line width=7.6pt] (\W,\H) -- (\r+\H,\H) arc[start angle=90,end angle=270,radius=\H] -- (\W,-\H);
      \draw[draw=orange!55,line width=3.6pt] (\W,\H) -- (\r+\H,\H) arc[start angle=90,end angle=270,radius=\H] -- (\W,-\H);
    \end{scope}}
  \node[small] at (1.55,0) {lumen};
  \node[small] at (-1.5,0.98) {cytosol};
  \node[small,anchor=north] at (1.2,-\H-0.16) {bilayer-lined wall};
  \node[lab] at (0,1.35) {(c) fenestration (Golgi)};
\end{scope}
\end{tikzpicture}

%% file: Nanopores-Protocells-arXiv.bbl
\providecommand{\noopsort}[1]{}\providecommand{\singleletter}[1]{#1}%
\begin{thebibliography}{10}
\expandafter\ifx\csname url\endcsname\relax
  \def\url#1{\texttt{#1}}\fi
\expandafter\ifx\csname urlprefix\endcsname\relax\def\urlprefix{URL }\fi
\expandafter\ifx\csname href\endcsname\relax
  \def\href#1#2{#2} \def\path#1{#1}\fi

\bibitem{morowitz_beginnings_1992}
H.~J. Morowitz, Beginnings of cellular life: metabolism recapitulates
  biogenesis, The {Bio}-origins series, Yale University Press, New Haven, 1992.

\bibitem{rasmussen_protocells_2009}
S.~Rasmussen (Ed.), Protocells: bridging nonliving and living matter, MIT
  Press, Cambridge, Mass, 2009, oCLC: 182913278.

\bibitem{smith_origin_2016}
E.~Smith, H.~J. Morowitz, The origin and nature of life on {Earth}: the
  emergence of the fourth geosphere, Cambridge University Press, New York, NY,
  2016.

\bibitem{mercier_excess_2013}
R.~Mercier, Y.~Kawai, J.~Errington,
  \href{https://linkinghub.elsevier.com/retrieve/pii/S0092867413001359}{Excess
  {Membrane} {Synthesis} {Drives} a {Primitive} {Mode} of {Cell}
  {Proliferation}}, Cell 152~(5) (2013) 997--1007.
\newblock \href {http://dx.doi.org/10.1016/j.cell.2013.01.043}
  {\path{doi:10.1016/j.cell.2013.01.043}}.
\newline\urlprefix\url{https://linkinghub.elsevier.com/retrieve/pii/S0092867413001359}

\bibitem{essig_pump-leak_1968}
A.~Essig,
  \href{https://linkinghub.elsevier.com/retrieve/pii/S0006349568864744}{The
  "{Pump}-{Leak}" {Model} and {Exchange} {Diffusion}}, Biophysical Journal
  8~(1) (1968) 53--63.
\newblock \href {http://dx.doi.org/10.1016/S0006-3495(68)86474-4}
  {\path{doi:10.1016/S0006-3495(68)86474-4}}.
\newline\urlprefix\url{https://linkinghub.elsevier.com/retrieve/pii/S0006349568864744}

\bibitem{miele_shape_2022}
Y.~Miele, G.~Holló, I.~Lagzi, F.~Rossi,
  \href{https://www.mdpi.com/2075-1729/12/6/841}{Shape {Deformation}, {Budding}
  and {Division} of {Giant} {Vesicles} and {Artificial} {Cells}: {A} {Review}},
  Life 12~(6) (2022) 841.
\newblock \href {http://dx.doi.org/10.3390/life12060841}
  {\path{doi:10.3390/life12060841}}.
\newline\urlprefix\url{https://www.mdpi.com/2075-1729/12/6/841}

\bibitem{beltran-heredia_modeling_2017}
E.~Beltran-Heredia, V.~G. Almendro-Vedia, F.~Monroy, F.~J. Cao,
  \href{http://journal.frontiersin.org/article/10.3389/fphys.2017.00312/full}{Modeling
  the {Mechanics} of {Cell} {Division}: {Influence} of {Spontaneous} {Membrane}
  {Curvature}, {Surface} {Tension}, and {Osmotic} {Pressure}}, Frontiers in
  Physiology 8 (2017) 312.
\newblock \href {http://dx.doi.org/10.3389/fphys.2017.00312}
  {\path{doi:10.3389/fphys.2017.00312}}.
\newline\urlprefix\url{http://journal.frontiersin.org/article/10.3389/fphys.2017.00312/full}

\bibitem{rubio-sanchez_thermally_2021}
R.~Rubio-Sánchez, D.~K. O’Flaherty, A.~Wang, F.~Coscia, G.~Petris,
  L.~Di~Michele, P.~Cicuta, C.~Bonfio,
  \href{https://pubs.acs.org/doi/10.1021/jacs.1c06595}{Thermally {Driven}
  {Membrane} {Phase} {Transitions} {Enable} {Content} {Reshuffling} in
  {Primitive} {Cells}}, Journal of the American Chemical Society 143~(40)
  (2021) 16589--16598.
\newblock \href {http://dx.doi.org/10.1021/jacs.1c06595}
  {\path{doi:10.1021/jacs.1c06595}}.
\newline\urlprefix\url{https://pubs.acs.org/doi/10.1021/jacs.1c06595}

\bibitem{nunes_palmeira_limits_2022}
R.~Nunes~Palmeira, M.~Colnaghi, S.~A. Harrison, A.~Pomiankowski, N.~Lane,
  \href{https://royalsocietypublishing.org/doi/10.1098/rspb.2022.1469}{The
  limits of metabolic heredity in protocells}, Proceedings of the Royal Society
  B: Biological Sciences 289~(1986) (2022) 20221469.
\newblock \href {http://dx.doi.org/10.1098/rspb.2022.1469}
  {\path{doi:10.1098/rspb.2022.1469}}.
\newline\urlprefix\url{https://royalsocietypublishing.org/doi/10.1098/rspb.2022.1469}

\bibitem{roy_effect_2022}
S.~Roy, S.~Sengupta, \href{https://www.mdpi.com/2075-1729/12/8/1227}{The
  {Effect} of {Environment} on the {Evolution} and {Proliferation} of
  {Protocells} of {Increasing} {Complexity}}, Life 12~(8) (2022) 1227.
\newblock \href {http://dx.doi.org/10.3390/life12081227}
  {\path{doi:10.3390/life12081227}}.
\newline\urlprefix\url{https://www.mdpi.com/2075-1729/12/8/1227}

\bibitem{attal_thermally_2021}
R.~Attal, L.~Schwartz,
  \href{https://linkinghub.elsevier.com/retrieve/pii/S000634952100686X}{Thermally
  driven fission of protocells}, Biophysical Journal 120~(18) (2021)
  3937--3959.
\newblock \href {http://dx.doi.org/10.1016/j.bpj.2021.08.020}
  {\path{doi:10.1016/j.bpj.2021.08.020}}.
\newline\urlprefix\url{https://linkinghub.elsevier.com/retrieve/pii/S000634952100686X}

\bibitem{liu_12-diacyl-phosphatidylcholine_2005}
J.~Liu, J.~C. Conboy,
  \href{https://linkinghub.elsevier.com/retrieve/pii/S0006349505728939}{1,2-{Diacyl}-{Phosphatidylcholine}
  {Flip}-{Flop} {Measured} {Directly} by {Sum}-{Frequency} {Vibrational}
  {Spectroscopy}}, Biophysical Journal 89~(4) (2005) 2522--2532.
\newblock \href {http://dx.doi.org/10.1529/biophysj.105.065672}
  {\path{doi:10.1529/biophysj.105.065672}}.
\newline\urlprefix\url{https://linkinghub.elsevier.com/retrieve/pii/S0006349505728939}

\bibitem{kornberg_inside-outside_1971}
R.~D. Kornberg, H.~M. McConnell, Inside-outside transitions of phospholipids in
  vesicle membranes, Biochemistry 10~(7) (1971) 1111--1120.
\newblock \href {http://dx.doi.org/10.1021/bi00783a003}
  {\path{doi:10.1021/bi00783a003}}.

\bibitem{marquardt_1h_2017}
D.~Marquardt, F.~A. Heberle, T.~Miti, B.~Eicher, E.~London, J.~Katsaras,
  G.~Pabst, {$^1$H} {NMR} shows slow phospholipid flip-flop in gel and fluid
  bilayers, Langmuir 33~(15) (2017) 3731--3741.
\newblock \href {http://dx.doi.org/10.1021/acs.langmuir.6b04485}
  {\path{doi:10.1021/acs.langmuir.6b04485}}.

\bibitem{john_transbilayer_2002}
K.~John, S.~Schreiber, J.~Kubelt, A.~Herrmann, P.~Müller,
  \href{https://linkinghub.elsevier.com/retrieve/pii/S0006349502753320}{Transbilayer
  {Movement} of {Phospholipids} at the {Main} {Phase} {Transition} of {Lipid}
  {Membranes}: {Implications} for {Rapid} {Flip}-{Flop} in {Biological}
  {Membranes}}, Biophysical Journal 83~(6) (2002) 3315--3323.
\newblock \href {http://dx.doi.org/10.1016/S0006-3495(02)75332-0}
  {\path{doi:10.1016/S0006-3495(02)75332-0}}.
\newline\urlprefix\url{https://linkinghub.elsevier.com/retrieve/pii/S0006349502753320}

\bibitem{matsuzaki_antimicrobial_1996}
K.~Matsuzaki, O.~Murase, N.~Fujii, K.~Miyajima,
  \href{https://pubs.acs.org/doi/10.1021/bi960016v}{An {Antimicrobial}
  {Peptide}, {Magainin} 2, {Induced} {Rapid} {Flip}-{Flop} of {Phospholipids}
  {Coupled} with {Pore} {Formation} and {Peptide} {Translocation}},
  Biochemistry 35~(35) (1996) 11361--11368.
\newblock \href {http://dx.doi.org/10.1021/bi960016v}
  {\path{doi:10.1021/bi960016v}}.
\newline\urlprefix\url{https://pubs.acs.org/doi/10.1021/bi960016v}

\bibitem{fattal_pore-forming_1994}
E.~Fattal, S.~Nir, R.~A. Parente, F.~C. Szoka,
  \href{https://pubs.acs.org/doi/abs/10.1021/bi00187a044}{Pore-{Forming}
  {Peptides} {Induce} {Rapid} {Phospholipid} {Flip}-{Flop} in {Membranes}},
  Biochemistry 33~(21) (1994) 6721--6731.
\newblock \href {http://dx.doi.org/10.1021/bi00187a044}
  {\path{doi:10.1021/bi00187a044}}.
\newline\urlprefix\url{https://pubs.acs.org/doi/abs/10.1021/bi00187a044}

\bibitem{hasan_effect_2018}
M.~Hasan, S.~K. Saha, M.~Yamazaki,
  \href{https://pubs.aip.org/jcp/article/148/24/245101/966338/Effect-of-membrane-tension-on-transbilayer}{Effect
  of membrane tension on transbilayer movement of lipids}, The Journal of
  Chemical Physics 148~(24) (2018) 245101.
\newblock \href {http://dx.doi.org/10.1063/1.5035148}
  {\path{doi:10.1063/1.5035148}}.
\newline\urlprefix\url{https://pubs.aip.org/jcp/article/148/24/245101/966338/Effect-of-membrane-tension-on-transbilayer}

\bibitem{levadny_rate_2013}
V.~Levadny, T.-a. Tsuboi, M.~Belaya, M.~Yamazaki,
  \href{https://pubs.acs.org/doi/10.1021/la304662p}{Rate {Constant} of
  {Tension}-{Induced} {Pore} {Formation} in {Lipid} {Membranes}}, Langmuir
  29~(12) (2013) 3848--3852.
\newblock \href {http://dx.doi.org/10.1021/la304662p}
  {\path{doi:10.1021/la304662p}}.
\newline\urlprefix\url{https://pubs.acs.org/doi/10.1021/la304662p}

\bibitem{gurtovenko_molecular_2007}
A.~A. Gurtovenko, I.~Vattulainen,
  \href{https://pubs.acs.org/doi/10.1021/jp077094k}{Molecular {Mechanism} for
  {Lipid} {Flip}-{Flops}}, The Journal of Physical Chemistry B 111~(48) (2007)
  13554--13559.
\newblock \href {http://dx.doi.org/10.1021/jp077094k}
  {\path{doi:10.1021/jp077094k}}.
\newline\urlprefix\url{https://pubs.acs.org/doi/10.1021/jp077094k}

\bibitem{tieleman_lipids_2006}
D.~P. Tieleman, S.-J. Marrink, Lipids out of equilibrium: Energetics of
  desorption and pore mediated flip-flop, Journal of the American Chemical
  Society 128~(38) (2006) 12462--12467.
\newblock \href {http://dx.doi.org/10.1021/ja0624321}
  {\path{doi:10.1021/ja0624321}}.

\bibitem{sapay_thermodynamics_2009}
N.~Sapay, W.~F.~D. Bennett, D.~P. Tieleman, Thermodynamics of flip-flop and
  desorption for a systematic series of phosphatidylcholine lipids, Soft Matter
  5 (2009) 3295.
\newblock \href {http://dx.doi.org/10.1039/B902376C}
  {\path{doi:10.1039/B902376C}}.

\bibitem{sakuma_pore_2010}
Y.~Sakuma, T.~Taniguchi, M.~Imai,
  \href{https://linkinghub.elsevier.com/retrieve/pii/S0006349510004327}{Pore
  {Formation} in a {Binary} {Giant} {Vesicle} {Induced} by {Cone}-{Shaped}
  {Lipids}}, Biophysical Journal 99~(2) (2010) 472--479.
\newblock \href {http://dx.doi.org/10.1016/j.bpj.2010.03.064}
  {\path{doi:10.1016/j.bpj.2010.03.064}}.
\newline\urlprefix\url{https://linkinghub.elsevier.com/retrieve/pii/S0006349510004327}

\bibitem{jimbo_role_2016}
T.~Jimbo, Y.~Sakuma, N.~Urakami, P.~Ziherl, M.~Imai, Role of inverse-cone-shape
  lipids in temperature-controlled self-reproduction of binary vesicles,
  Biophysical Journal 110~(7) (2016) 1551--1562.
\newblock \href {http://dx.doi.org/10.1016/j.bpj.2016.02.028}
  {\path{doi:10.1016/j.bpj.2016.02.028}}.

\bibitem{sakuma_vesicles_2015}
Y.~Sakuma, M.~Imai, From vesicles to protocells: The roles of amphiphilic
  molecules, Life 5~(1) (2015) 651--675.
\newblock \href {http://dx.doi.org/10.3390/life5010651}
  {\path{doi:10.3390/life5010651}}.

\bibitem{flickinger_fenestrated_1969}
C.~J. Flickinger,
  \href{https://onlinelibrary.wiley.com/doi/10.1002/ar.1091630105}{Fenestrated
  cisternae in the {Golgi} apparatus of the epididymis}, The Anatomical Record
  163~(1) (1969) 39--53.
\newblock \href {http://dx.doi.org/10.1002/ar.1091630105}
  {\path{doi:10.1002/ar.1091630105}}.
\newline\urlprefix\url{https://onlinelibrary.wiley.com/doi/10.1002/ar.1091630105}

\bibitem{klumperman_architecture_2011}
J.~Klumperman,
  \href{http://cshperspectives.cshlp.org/lookup/doi/10.1101/cshperspect.a005181}{Architecture
  of the {Mammalian} {Golgi}}, Cold Spring Harbor Perspectives in Biology 3~(7)
  (2011) a005181--a005181.
\newblock \href {http://dx.doi.org/10.1101/cshperspect.a005181}
  {\path{doi:10.1101/cshperspect.a005181}}.
\newline\urlprefix\url{http://cshperspectives.cshlp.org/lookup/doi/10.1101/cshperspect.a005181}

\bibitem{akimov_pore_2017}
S.~A. Akimov, P.~E. Volynsky, T.~R. Galimzyanov, P.~I. Kuzmin, K.~V. Pavlov,
  O.~V. Batishchev,
  \href{https://www.nature.com/articles/s41598-017-12127-7}{Pore formation in
  lipid membrane {I}: {Continuous} reversible trajectory from intact bilayer
  through hydrophobic defect to transversal pore}, Scientific Reports 7~(1)
  (2017) 12152.
\newblock \href {http://dx.doi.org/10.1038/s41598-017-12127-7}
  {\path{doi:10.1038/s41598-017-12127-7}}.
\newline\urlprefix\url{https://www.nature.com/articles/s41598-017-12127-7}

\bibitem{kopelevich_correlation_2015}
D.~I. Kopelevich, J.~F. Nagle,
  \href{https://pubs.aip.org/jcp/article/143/15/154702/825546/Correlation-between-length-and-tilt-of-lipid-tails}{Correlation
  between length and tilt of lipid tails}, The Journal of Chemical Physics
  143~(15) (2015) 154702.
\newblock \href {http://dx.doi.org/10.1063/1.4932971}
  {\path{doi:10.1063/1.4932971}}.
\newline\urlprefix\url{https://pubs.aip.org/jcp/article/143/15/154702/825546/Correlation-between-length-and-tilt-of-lipid-tails}

\bibitem{helfrich_elastic_1973}
W.~Helfrich,
  \href{https://www.degruyter.com/document/doi/10.1515/znc-1973-11-1209/html}{Elastic
  {Properties} of {Lipid} {Bilayers}: {Theory} and {Possible} {Experiments}},
  Zeitschrift für Naturforschung C 28~(11-12) (1973) 693--703.
\newblock \href {http://dx.doi.org/10.1515/znc-1973-11-1209}
  {\path{doi:10.1515/znc-1973-11-1209}}.
\newline\urlprefix\url{https://www.degruyter.com/document/doi/10.1515/znc-1973-11-1209/html}

\bibitem{steigmann_fluid_1999}
D.~J. Steigmann, Fluid films with curvature elasticity, Archive for Rational
  Mechanics and Analysis 150 (1999) 127--152.
\newblock \href {http://dx.doi.org/10.1007/s002050050183}
  {\path{doi:10.1007/s002050050183}}.

\bibitem{antonov_appearance_1980}
V.~F. Antonov, V.~V. Petrov, A.~A. Molnar, D.~A. Predvoditelev, A.~S. Ivanov,
  \href{https://www.nature.com/articles/283585a0}{The appearance of single-ion
  channels in unmodified lipid bilayer membranes at the phase transition
  temperature}, Nature 283~(5747) (1980) 585--586.
\newblock \href {http://dx.doi.org/10.1038/283585a0}
  {\path{doi:10.1038/283585a0}}.
\newline\urlprefix\url{https://www.nature.com/articles/283585a0}

\bibitem{gallaher_ion-channel-like_2010}
J.~Gallaher, K.~Wodzi{\'n}ska, T.~Heimburg, M.~Bier,
  \href{https://link.aps.org/doi/10.1103/PhysRevE.81.061925}{Ion-channel-like
  behavior in lipid bilayer membranes at the melting transition}, Physical
  Review E 81~(6) (2010) 061925.
\newblock \href {http://dx.doi.org/10.1103/PhysRevE.81.061925}
  {\path{doi:10.1103/PhysRevE.81.061925}}.
\newline\urlprefix\url{https://link.aps.org/doi/10.1103/PhysRevE.81.061925}

\bibitem{hamm_kozlov_2000}
M.~Hamm, M.~M. Kozlov, Elastic energy of tilt and bending of fluid membranes,
  The European Physical Journal E 3~(4) (2000) 323--335.
\newblock \href {http://dx.doi.org/10.1007/s101890070003}
  {\path{doi:10.1007/s101890070003}}.

\bibitem{chaieb_spontaneous_1998}
S.~Chaieb, S.~Rica,
  \href{https://link.aps.org/doi/10.1103/PhysRevE.58.7733}{Spontaneous
  curvature-induced pearling instability}, Physical Review E 58~(6) (1998)
  7733--7737.
\newblock \href {http://dx.doi.org/10.1103/PhysRevE.58.7733}
  {\path{doi:10.1103/PhysRevE.58.7733}}.
\newline\urlprefix\url{https://link.aps.org/doi/10.1103/PhysRevE.58.7733}

\bibitem{berger_differential_1988_fr}
M.~Berger, B.~Gostiaux, G{\'e}om{\'e}trie diff{\'e}rentielle~:
  vari{\'e}t{\'e}s, courbes et surfaces, Math{\'e}matiques, Presses
  Universitaires de France, Paris, 1987.

\bibitem{kollmitzer2013monolayer}
B.~Kollmitzer, P.~Heftberger, M.~Rappolt, G.~Pabst,
  \href{https://pubs.rsc.org/en/content/articlelanding/2013/sm/c3sm51829a}{Monolayer
  spontaneous curvature of raft-forming membrane lipids}, Soft Matter 9~(45)
  (2013) 10877--10884.
\newblock \href {http://dx.doi.org/10.1039/C3SM51829A}
  {\path{doi:10.1039/C3SM51829A}}.
\newline\urlprefix\url{https://pubs.rsc.org/en/content/articlelanding/2013/sm/c3sm51829a}

\bibitem{rawicz_effect_2000}
W.~Rawicz, K.~Olbrich, T.~McIntosh, D.~Needham, E.~Evans,
  \href{https://linkinghub.elsevier.com/retrieve/pii/S0006349500762953}{Effect
  of {Chain} {Length} and {Unsaturation} on {Elasticity} of {Lipid}
  {Bilayers}}, Biophysical Journal 79~(1) (2000) 328--339.
\newblock \href {http://dx.doi.org/10.1016/S0006-3495(00)76295-3}
  {\path{doi:10.1016/S0006-3495(00)76295-3}}.
\newline\urlprefix\url{https://linkinghub.elsevier.com/retrieve/pii/S0006349500762953}

\bibitem{deamer_role_2017}
D.~Deamer, The role of lipid membranes in life's origin, Life 7~(1) (2017) 5.
\newblock \href {http://dx.doi.org/10.3390/life7010005}
  {\path{doi:10.3390/life7010005}}.

\bibitem{hanczyc_experimental_2003}
M.~M. Hanczyc, S.~M. Fujikawa, J.~W. Szostak, Experimental models of primitive
  cellular compartments: Encapsulation, growth, and division, Science
  302~(5645) (2003) 618--622.
\newblock \href {http://dx.doi.org/10.1126/science.1089904}
  {\path{doi:10.1126/science.1089904}}.

\bibitem{hu_determining_2012}
M.~Hu, J.~J. Briguglio, M.~Deserno, Determining the {Gaussian} curvature
  modulus of lipid membranes in simulations, Biophysical Journal 102~(6) (2012)
  1403--1410.
\newblock \href {http://dx.doi.org/10.1016/j.bpj.2012.02.013}
  {\path{doi:10.1016/j.bpj.2012.02.013}}.

\bibitem{hu_gaussian_2013}
M.~Hu, D.~H. de~Jong, S.~J. Marrink, M.~Deserno, Gaussian curvature elasticity
  determined from global shape transformations and local stress distributions:
  a comparative study using the {MARTINI} model, Faraday Discussions 161 (2013)
  365--382.
\newblock \href {http://dx.doi.org/10.1039/C2FD20087B}
  {\path{doi:10.1039/C2FD20087B}}.

\bibitem{zelisko_determining_2017}
M.~Zelisko, F.~Ahmadpoor, H.~Gao, P.~Sharma, Determining the {Gaussian} modulus
  and edge properties of {2D} materials: from graphene to lipid bilayers,
  Physical Review Letters 119~(6) (2017) 068002.
\newblock \href {http://dx.doi.org/10.1103/PhysRevLett.119.068002}
  {\path{doi:10.1103/PhysRevLett.119.068002}}.

\bibitem{kulkarni_fluctuations_2023}
Y.~Kulkarni, Fluctuations of active membranes with nonlinear curvature
  elasticity, Journal of the Mechanics and Physics of Solids 173 (2023) 105240.
\newblock \href {http://dx.doi.org/10.1016/j.jmps.2023.105240}
  {\path{doi:10.1016/j.jmps.2023.105240}}.

\bibitem{seelig_deuterium_1977}
J.~Seelig,
  \href{https://www.cambridge.org/core/product/identifier/S0033583500002948/type/journal_article}{Deuterium
  magnetic resonance: theory and application to lipid membranes}, Quarterly
  Reviews of Biophysics 10~(3) (1977) 353--418.
\newblock \href {http://dx.doi.org/10.1017/S0033583500002948}
  {\path{doi:10.1017/S0033583500002948}}.
\newline\urlprefix\url{https://www.cambridge.org/core/product/identifier/S0033583500002948/type/journal_article}

\bibitem{leikin1996measured}
S.~Leikin, M.~M. Kozlov, N.~L. Fuller, R.~P. Rand, Measured effects of
  diacylglycerol on structural and elastic properties of phospholipid
  membranes, Biophysical Journal 71~(5) (1996) 2623--2632.
\newblock \href {http://dx.doi.org/10.1016/S0006-3495(96)79454-7}
  {\path{doi:10.1016/S0006-3495(96)79454-7}}.

\bibitem{boal_mechanics_2012}
D.~H. Boal, Mechanics of the cell, 2nd Edition, Cambridge university press,
  Cambridge (GB), 2012.

\bibitem{melikov_2001}
K.~C. Melikov, V.~A. Frolov, A.~Shcherbakov, A.~V. Samsonov, Y.~A. Chizmadzhev,
  L.~V. Chernomordik, Voltage-induced nonconductive pre-pores and metastable
  single pores in unmodified planar lipid bilayer, Biophysical Journal 80~(4)
  (2001) 1829--1836.
\newblock \href {http://dx.doi.org/10.1016/S0006-3495(01)76153-X}
  {\path{doi:10.1016/S0006-3495(01)76153-X}}.

\bibitem{karatekin_cascades_2003}
E.~Karatekin, O.~Sandre, H.~Guitouni, N.~Borghi, P.-H. Puech,
  F.~Brochard-Wyart,
  \href{https://linkinghub.elsevier.com/retrieve/pii/S0006349503749819}{Cascades
  of {Transient} {Pores} in {Giant} {Vesicles}: {Line} {Tension} and
  {Transport}}, Biophysical Journal 84~(3) (2003) 1734--1749.
\newblock \href {http://dx.doi.org/10.1016/S0006-3495(03)74981-9}
  {\path{doi:10.1016/S0006-3495(03)74981-9}}.
\newline\urlprefix\url{https://linkinghub.elsevier.com/retrieve/pii/S0006349503749819}

\bibitem{fuller_influence_2001}
N.~Fuller, R.~P. Rand, The influence of lysolipids on the spontaneous curvature
  and bending elasticity of phospholipid membranes, Biophysical Journal 81~(1)
  (2001) 243--254.
\newblock \href {http://dx.doi.org/10.1016/S0006-3495(01)75695-0}
  {\path{doi:10.1016/S0006-3495(01)75695-0}}.

\bibitem{barenblatt_scaling_1996}
G.~I. Barenblatt, Scaling, Self-Similarity, and Intermediate Asymptotics,
  Vol.~14 of Cambridge Texts in Applied Mathematics, Cambridge University
  Press, Cambridge, 1996.
\newblock \href {http://dx.doi.org/10.1017/CBO9781107050242}
  {\path{doi:10.1017/CBO9781107050242}}.

\bibitem{vlahovska_electrohydrodynamic_2009}
P.~M. Vlahovska, R.~Serral~Graci{\`a}, S.~Aranda-Espinoza, R.~Dimova,
  Electrohydrodynamic model of vesicle deformation in alternating electric
  fields, Biophysical Journal 96~(12) (2009) 4789--4803.
\newblock \href {http://dx.doi.org/10.1016/j.bpj.2009.03.054}
  {\path{doi:10.1016/j.bpj.2009.03.054}}.

\bibitem{asgari_free_2015}
M.~Asgari, A.~Biria, Free energy of the edge of an open lipid bilayer based on
  the interactions of its constituent molecules, International Journal of
  Non-Linear Mechanics 76 (2015) 135--143.
\newblock \href {http://dx.doi.org/10.1016/j.ijnonlinmec.2015.06.001}
  {\path{doi:10.1016/j.ijnonlinmec.2015.06.001}}.

\bibitem{portet_new_2010}
T.~Portet, R.~Dimova, A new method for measuring edge tensions and stability of
  lipid bilayers: Effect of membrane composition, Biophysical Journal 99~(10)
  (2010) 3264--3273.
\newblock \href {http://dx.doi.org/10.1016/j.bpj.2010.09.032}
  {\path{doi:10.1016/j.bpj.2010.09.032}}.

\bibitem{litster_stability_1975}
J.~D. Litster, Stability of lipid bilayers and red blood cell membranes,
  Physics Letters A 53~(3) (1975) 193--194.

\bibitem{taupin_osmotic_1975}
C.~Taupin, M.~Dvolaitzky, C.~Sauterey, Osmotic pressure-induced pores in
  phospholipid vesicles, Biochemistry 14~(21) (1975) 4771--4775.
\newblock \href {http://dx.doi.org/10.1021/bi00692a032}
  {\path{doi:10.1021/bi00692a032}}.

\bibitem{Blicher2009}
A.~Blicher, K.~Wodzi{\'n}ska, M.~Fidorra, M.~Winterhalter, T.~Heimburg, The
  temperature dependence of lipid membrane permeability, its quantized nature,
  and the influence of anesthetics, Biophysical Journal 96 (2009) 4581--4591.
\newblock \href {http://dx.doi.org/10.1016/j.bpj.2009.01.062}
  {\path{doi:10.1016/j.bpj.2009.01.062}}.

\bibitem{neu_asymptotic_1999}
J.~C. Neu, W.~Krassowska, Asymptotic model of electroporation, Physical Review
  E 59~(3) (1999) 3471--3482.
\newblock \href {http://dx.doi.org/10.1103/PhysRevE.59.3471}
  {\path{doi:10.1103/PhysRevE.59.3471}}.

\bibitem{glaser_reversible_1988}
R.~W. Glaser, S.~L. Leikin, L.~V. Chernomordik, V.~F. Pastushenko, A.~I.
  Sokirko, Reversible electrical breakdown of lipid bilayers: formation and
  evolution of pores, Biochimica et Biophysica Acta (BBA) - Biomembranes
  940~(2) (1988) 275--287.

\bibitem{allhusen_ins_2017}
J.~S. Allhusen, J.~C. Conboy,
  \href{https://pubs.acs.org/doi/10.1021/acs.accounts.6b00435}{The {Ins} and
  {Outs} of {Lipid} {Flip}-{Flop}}, Accounts of Chemical Research 50~(1) (2017)
  58--65.
\newblock \href {http://dx.doi.org/10.1021/acs.accounts.6b00435}
  {\path{doi:10.1021/acs.accounts.6b00435}}.
\newline\urlprefix\url{https://pubs.acs.org/doi/10.1021/acs.accounts.6b00435}

\bibitem{anglin_free_2010}
T.~C. Anglin, M.~P. Cooper, H.~Li, K.~Chandler, J.~C. Conboy,
  \href{https://pubs.acs.org/doi/10.1021/jp909134g}{Free {Energy} and {Entropy}
  of {Activation} for {Phospholipid} {Flip}-{Flop} in {Planar} {Supported}
  {Lipid} {Bilayers}}, The Journal of Physical Chemistry B 114~(5) (2010)
  1903--1914.
\newblock \href {http://dx.doi.org/10.1021/jp909134g}
  {\path{doi:10.1021/jp909134g}}.
\newline\urlprefix\url{https://pubs.acs.org/doi/10.1021/jp909134g}

\bibitem{contreras_transbilayer_2010}
F.-X. Contreras, L.~Sánchez-Magraner, A.~Alonso, F.~M. Goñi,
  \href{https://febs.onlinelibrary.wiley.com/doi/10.1016/j.febslet.2009.12.049}{Transbilayer
  ( \textit{flip-flop} ) lipid motion and lipid scrambling in membranes}, FEBS
  Letters 584~(9) (2010) 1779--1786.
\newblock \href {http://dx.doi.org/10.1016/j.febslet.2009.12.049}
  {\path{doi:10.1016/j.febslet.2009.12.049}}.
\newline\urlprefix\url{https://febs.onlinelibrary.wiley.com/doi/10.1016/j.febslet.2009.12.049}

\bibitem{gurtovenko_ion_2007}
A.~A. Gurtovenko, I.~Vattulainen,
  \href{https://linkinghub.elsevier.com/retrieve/pii/S0006349507709967}{Ion
  {Leakage} through {Transient} {Water} {Pores} in {Protein}-{Free} {Lipid}
  {Membranes} {Driven} by {Transmembrane} {Ionic} {Charge} {Imbalance}},
  Biophysical Journal 92~(6) (2007) 1878--1890.
\newblock \href {http://dx.doi.org/10.1529/biophysj.106.094797}
  {\path{doi:10.1529/biophysj.106.094797}}.
\newline\urlprefix\url{https://linkinghub.elsevier.com/retrieve/pii/S0006349507709967}

\bibitem{kornberg_lateral_1971}
R.~D. Kornberg, H.~M. McConnell, Lateral diffusion of phospholipids in a
  vesicle membrane, Proceedings of the National Academy of Sciences 68~(10)
  (1971) 2564--2568.
\newblock \href {http://dx.doi.org/10.1073/pnas.68.10.2564}
  {\path{doi:10.1073/pnas.68.10.2564}}.

\bibitem{kamp_ph_1992}
F.~Kamp, J.~A. Hamilton, {pH} gradients across phospholipid membranes caused by
  fast flip-flop of un-ionized fatty acids, Proceedings of the National Academy
  of Sciences 89~(23) (1992) 11367--11370.
\newblock \href {http://dx.doi.org/10.1073/pnas.89.23.11367}
  {\path{doi:10.1073/pnas.89.23.11367}}.

\bibitem{brockman_dipole_1994}
H.~Brockman,
  \href{https://linkinghub.elsevier.com/retrieve/pii/0009308494901740}{Dipole
  potential of lipid membranes}, Chemistry and Physics of Lipids 73~(1-2)
  (1994) 57--79.
\newblock \href {http://dx.doi.org/10.1016/0009-3084(94)90174-0}
  {\path{doi:10.1016/0009-3084(94)90174-0}}.
\newline\urlprefix\url{https://linkinghub.elsevier.com/retrieve/pii/0009308494901740}

\bibitem{mashaghi_hydration_2012}
A.~Mashaghi, P.~Partovi-Azar, T.~Jadidi, N.~Nafari, P.~Maass, M.~R.~R. Tabar,
  M.~Bonn, H.~J. Bakker,
  \href{https://pubs.aip.org/jcp/article/136/11/114709/71361/Hydration-strongly-affects-the-molecular-and}{Hydration
  strongly affects the molecular and electronic structure of membrane
  phospholipids}, The Journal of Chemical Physics 136~(11) (2012) 114709.
\newblock \href {http://dx.doi.org/10.1063/1.3694280}
  {\path{doi:10.1063/1.3694280}}.
\newline\urlprefix\url{https://pubs.aip.org/jcp/article/136/11/114709/71361/Hydration-strongly-affects-the-molecular-and}

\bibitem{efimova_modulation_2023}
S.~S. Efimova, O.~S. Ostroumova,
  \href{https://www.mdpi.com/2077-0375/13/4/453}{Modulation of the {Dipole}
  {Potential} of {Model} {Lipid} {Membranes} with {Phytochemicals}: {Molecular}
  {Mechanisms}, {Structure}, {Activity} {Relationships}, and {Implications} in
  {Reconstituted} {Ion} {Channels}}, Membranes 13~(4) (2023) 453.
\newblock \href {http://dx.doi.org/10.3390/membranes13040453}
  {\path{doi:10.3390/membranes13040453}}.
\newline\urlprefix\url{https://www.mdpi.com/2077-0375/13/4/453}

\bibitem{mashl_anomalously_2003}
R.~J. Mashl, S.~Joseph, N.~R. Aluru, E.~Jakobsson,
  \href{https://pubs.acs.org/doi/10.1021/nl0340226}{Anomalously {Immobilized}
  {Water}: {A} {New} {Water} {Phase} {Induced} by {Confinement} in
  {Nanotubes}}, Nano Letters 3~(5) (2003) 589--592.
\newblock \href {http://dx.doi.org/10.1021/nl0340226}
  {\path{doi:10.1021/nl0340226}}.
\newline\urlprefix\url{https://pubs.acs.org/doi/10.1021/nl0340226}

\bibitem{neek-amal_commensurability_2016}
M.~Neek-Amal, F.~M. Peeters, I.~V. Grigorieva, A.~K. Geim,
  \href{https://pubs.acs.org/doi/10.1021/acsnano.6b00187}{Commensurability
  {Effects} in {Viscosity} of {Nanoconfined} {Water}}, ACS Nano 10~(3) (2016)
  3685--3692.
\newblock \href {http://dx.doi.org/10.1021/acsnano.6b00187}
  {\path{doi:10.1021/acsnano.6b00187}}.
\newline\urlprefix\url{https://pubs.acs.org/doi/10.1021/acsnano.6b00187}

\bibitem{wu_wettability_2017}
K.~Wu, Z.~Chen, J.~Li, X.~Li, J.~Xu, X.~Dong,
  \href{https://pnas.org/doi/full/10.1073/pnas.1612608114}{Wettability effect
  on nanoconfined water flow}, Proceedings of the National Academy of Sciences
  114~(13) (2017) 3358--3363.
\newblock \href {http://dx.doi.org/10.1073/pnas.1612608114}
  {\path{doi:10.1073/pnas.1612608114}}.
\newline\urlprefix\url{https://pnas.org/doi/full/10.1073/pnas.1612608114}

\bibitem{zhu_coupled_2009}
T.~F. Zhu, J.~W. Szostak, Coupled growth and division of model protocell
  membranes, Journal of the American Chemical Society 131~(15) (2009)
  5705--5713.
\newblock \href {http://dx.doi.org/10.1021/ja900919c}
  {\path{doi:10.1021/ja900919c}}.

\bibitem{baffou_critique_2014}
G.~Baffou, H.~Rigneault, D.~Marguet, L.~Jullien, A critique of methods for
  temperature imaging in single cells, Nature Methods 11~(9) (2014) 899--901.
\newblock \href {http://dx.doi.org/10.1038/nmeth.3073}
  {\path{doi:10.1038/nmeth.3073}}.

\bibitem{svetina_membrane_1989}
S.~Svetina, B.~{\v{Z}}ek{\v{s}}, Membrane bending energy and shape
  determination of phospholipid vesicles and red blood cells, European
  Biophysics Journal 17~(2) (1989) 101--111.
\newblock \href {http://dx.doi.org/10.1007/BF00257107}
  {\path{doi:10.1007/BF00257107}}.

\bibitem{seifert_configurations_1997}
U.~Seifert, Configurations of fluid membranes and vesicles, Advances in Physics
  46~(1) (1997) 13--137.
\newblock \href {http://dx.doi.org/10.1080/00018739700101488}
  {\path{doi:10.1080/00018739700101488}}.

\bibitem{chen_membrane_2004}
I.~A. Chen, J.~W. Szostak, Membrane growth can generate a transmembrane {pH}
  gradient in fatty acid vesicles, Proceedings of the National Academy of
  Sciences 101~(21) (2004) 7965--7970.
\newblock \href {http://dx.doi.org/10.1073/pnas.0308045101}
  {\path{doi:10.1073/pnas.0308045101}}.

\bibitem{nagle_structure_2000}
J.~F. Nagle, S.~Tristram-Nagle,
  \href{https://linkinghub.elsevier.com/retrieve/pii/S0304415700000162}{Structure
  of lipid bilayers}, Biochimica et Biophysica Acta (BBA) - Reviews on
  Biomembranes 1469~(3) (2000) 159--195.
\newblock \href {http://dx.doi.org/10.1016/S0304-4157(00)00016-2}
  {\path{doi:10.1016/S0304-4157(00)00016-2}}.
\newline\urlprefix\url{https://linkinghub.elsevier.com/retrieve/pii/S0304415700000162}

\bibitem{bockmann_kinetics_2008}
R.~A. B\"ockmann, B.~L. De~Groot, S.~Kakorin, E.~Neumann, H.~Grubmüller,
  \href{https://linkinghub.elsevier.com/retrieve/pii/S0006349508701449}{Kinetics,
  {Statistics}, and {Energetics} of {Lipid} {Membrane} {Electroporation}
  {Studied} by {Molecular} {Dynamics} {Simulations}}, Biophysical Journal
  95~(4) (2008) 1837--1850.
\newblock \href {http://dx.doi.org/10.1529/biophysj.108.129437}
  {\path{doi:10.1529/biophysj.108.129437}}.
\newline\urlprefix\url{https://linkinghub.elsevier.com/retrieve/pii/S0006349508701449}

\bibitem{antonov_soft_2005}
V.~F. Antonov, A.~A. Anosov, V.~P. Norik, E.~Y. Smirnova,
  \href{http://link.springer.com/10.1007/s00249-004-0438-8}{Soft perforation of
  planar bilayer lipid membranes of dipalmitoylphosphatidylcholine at the
  temperature of the phase transition from the liquid crystalline to the gel
  state}, European Biophysics Journal 34~(2) (2005) 155--162.
\newblock \href {http://dx.doi.org/10.1007/s00249-004-0438-8}
  {\path{doi:10.1007/s00249-004-0438-8}}.
\newline\urlprefix\url{http://link.springer.com/10.1007/s00249-004-0438-8}

\bibitem{seeger_domain_2005}
H.~M. Seeger, M.~Fidorra, T.~Heimburg,
  \href{https://onlinelibrary.wiley.com/doi/10.1002/masy.200550109}{Domain
  {Size} and {Fluctuations} at {Domain} {Interfaces} in {Lipid} {Mixtures}},
  Macromolecular Symposia 219~(1) (2005) 85--96.
\newblock \href {http://dx.doi.org/10.1002/masy.200550109}
  {\path{doi:10.1002/masy.200550109}}.
\newline\urlprefix\url{https://onlinelibrary.wiley.com/doi/10.1002/masy.200550109}

\bibitem{gramse_nanoscale_2013}
G.~Gramse, A.~Dols-Perez, M.~Edwards, L.~Fumagalli, G.~Gomila,
  \href{https://linkinghub.elsevier.com/retrieve/pii/S0006349513002014}{Nanoscale
  {Measurement} of the {Dielectric} {Constant} of {Supported} {Lipid}
  {Bilayers} in {Aqueous} {Solutions} with {Electrostatic} {Force}
  {Microscopy}}, Biophysical Journal 104~(6) (2013) 1257--1262.
\newblock \href {http://dx.doi.org/10.1016/j.bpj.2013.02.011}
  {\path{doi:10.1016/j.bpj.2013.02.011}}.
\newline\urlprefix\url{https://linkinghub.elsevier.com/retrieve/pii/S0006349513002014}

\bibitem{wang_determining_2016}
X.~Wang, M.~Deserno,
  \href{https://pubs.acs.org/doi/10.1021/acs.jpcb.6b02016}{Determining the
  {Lipid} {Tilt} {Modulus} by {Simulating} {Membrane} {Buckles}}, The Journal
  of Physical Chemistry B 120~(26) (2016) 6061--6073.
\newblock \href {http://dx.doi.org/10.1021/acs.jpcb.6b02016}
  {\path{doi:10.1021/acs.jpcb.6b02016}}.
\newline\urlprefix\url{https://pubs.acs.org/doi/10.1021/acs.jpcb.6b02016}

\bibitem{kellogg_foundations_1929}
O.~D. Kellogg, Foundations of {Potential} {Theory}, no. v.31 in Grundlehren der
  {Mathematischen} {Wissenschaften} {Ser}, Springer Berlin / Heidelberg,
  Berlin, Heidelberg, 1929.

\bibitem{durand_fonctions_1955}
{\'E}.~Durand,
  \href{https://afst.centre-mersenne.org/article/AFST_1955_4_19__161_0.pdf}{Les
  fonctions discontinues de l'{\'e}lectrostatique et de la
  magn{\'e}tostatique}, Annales de la Facult{\'e} des Sciences de Toulouse, 4e
  s{\'e}rie 19 (1955) 161--174.
\newline\urlprefix\url{https://afst.centre-mersenne.org/article/AFST_1955_4_19__161_0.pdf}

\bibitem{durand_electrostatique_1964}
{\'E}.~Durand, {\'E}lectrostatique. Tome {I}. Les distributions, Masson, Paris,
  1964.

\bibitem{winterhalter_effect_1988}
M.~Winterhalter, W.~Helfrich,
  \href{https://pubs.acs.org/doi/abs/10.1021/j100335a004}{Effect of surface
  charge on the curvature elasticity of membranes}, The Journal of Physical
  Chemistry 92~(24) (1988) 6865--6867.
\newblock \href {http://dx.doi.org/10.1021/j100335a004}
  {\path{doi:10.1021/j100335a004}}.
\newline\urlprefix\url{https://pubs.acs.org/doi/abs/10.1021/j100335a004}

\bibitem{morse_methods_1953}
P.~M. Morse, H.~Feshbach, Methods of Theoretical Physics, McGraw-Hill, New
  York, 1953.

\end{thebibliography}
